\documentclass[letterpaper]{article}
\usepackage[T1]{fontenc}

\usepackage{subfiles}

\usepackage{geometry}
\usepackage{setspace}
\usepackage{amsmath} 

\usepackage{diagbox}
\usepackage{graphicx}
\usepackage{makecell}
\usepackage{tabularx}
\usepackage{float}
\newfloat{scheme}{htbp}{los}
\floatname{scheme}{Scheme}
\floatname{chart}{Chart}
\newfloat{graph}{htbp}{loh}
\usepackage[normalem]{ulem}

\usepackage{chemformula} 

\usepackage[version = 4]{mhchem} 

\usepackage{caption, subcaption}
\usepackage{xcolor}
\usepackage{booktabs}
\usepackage{comment}
\usepackage{amsmath}
\usepackage{siunitx}
\usepackage{wrapfig}
\usepackage{amssymb}
\usepackage{braket}
\usepackage{titling}

\usepackage[backend=biber]{biblatex} 
\usepackage{hyperref}
\usepackage{cleveref}
\usepackage{xr}

\usepackage{authblk}
\author[1,2]{Filip Novak}
\author[1,2]{Juliane Heitkämper}
\author[1,2]{Andreas Tsevas}
\author[3]{Pavle Nikacevic}
\author[1,2]{Elias Walter}
\author[1,2,4]{Lorenz Omran}
\author[3]{Alejandro Cadavid}
\author[3]{Narendra N. Hegade}
\author[3]{Archismita Dalal}
\author[3]{Mahul Pandey}
\author[3]{Gernot Füchsel}
\author[1,2]{Birger Horstmann*}

\affil[1]{Institute of Engineering Thermodynamics, German Aerospace Center (DLR), Wilhelm-Runge-Str. 10, 89081 Ulm, Germany}
\affil[2]{Helmholtz Institute Ulm, Helmholtzstr. 11, 89081 Ulm, Germany}
\affil[3]{Kipu Quantum GmbH, Greifswalderstrasse 212, 10405 Berlin, Germany}
\affil[4]{Department of Chemistry, University of Oxford, Physical and Theoretical Chemistry Laboratory, South Parks Road, Oxford OX1 3QZ, United Kingdom}

\title{Calculating Reduction Properties of Organic Battery Materials using Quantum Computers: How Close are Current Quantum Simulations to Reality?}
\date{*Email: birger.horstmann@dlr.de}

\begin{document} \sloppy

\maketitle
\setcounter{section}{0}

\begin{abstract}
In this work, we present a comprehensive quantum simulation study of key organic materials relevant for battery technology, using a novel variational quantum eigensolver (VQE) ansatz called hybrid digitized counterdiabatic quantum computing (h-DCQC). We focus on benzoquinone (BQ), a prototypical building block of organic electrode materials, and ethylene carbonate (EC), a major component of battery electrolytes. We investigate their electronic structure across redox states and demonstrate that EC shows relatively weak electron correlation, while BQ displays pronounced static correlation due to extensive $\pi$-electron delocalization. This makes BQ a compelling candidate for quantum simulation and a demanding test case for quantum algorithms. We further emphasize rigorous quantum chemical pre- and post-processing and investigate the influence of active orbital selection, the orbital basis, and hardware noise to go beyond pure algorithmic testing to ensure that our results are not only computationally efficient but also chemically meaningful.
Through various benchmarking tests, we show that the h-DCQC ansatz offers numerous advantages in terms of resource requirements compared to several commonly used flavors of VQE, while still maintaining a high degree of accuracy.  
We validate our approach by comparing computed electron affinities to classical benchmarks and experimental data, demonstrating that accurate predictions require going beyond a solution confined to an active space alone. Therefore, we expand our workflow by including dynamic correlation effects of the inactive orbitals through quantum measurements of reduced density matrices. Finally, we systematically analyze the impact of dominant noise sources and quantify the required hardware improvements necessary to achieve accurate simulations.
\end{abstract}

\newpage
\twocolumn

\section{Introduction}
Quantum chemistry is widely regarded as one of the most promising applications of quantum computing because electronic structure problems are intrinsically quantum mechanical, and computationally challenging for classical computers~\cite{AspuruGuzik2005,doi:10.1021/acs.chemrev.8b00803, QuantumCompChem}. Exact electronic structure methods, such as full configuration interaction (FCI), represent the exact wave function within a finite one-electron basis as a linear combination of Slater determinants, where the number of determinants scales combinatorially with the number of molecular orbitals and electrons. The resulting computational cost limits the application of FCI to only the smallest chemical systems, even on modern supercomputers. 
Many chemical systems can be described quite accurately by using approximate electronic structure methods. In practice, however, the issue is that there is no single classical method that combines broad applicability, systematic improvability, and favorable computational scaling for a wide range of chemical systems. \\

Quantum computers offer a fundamentally different way to represent many-electron wave functions that avoids the explicit storage of an exponentially large number of Slater determinant coefficients. The anticipated advantage of quantum computers arises from the efficient encoding of $N$ spin orbitals onto an $\mathcal{O}(N)$ qubit register. Efficient state preparation and measurement of chemically relevant observables remain, however, major challenges. 
To tackle the electronic structure problem with the limited abilities of current noisy intermediate-scale quantum (NISQ) hardware, hybrid quantum-classical approaches
such as the variational quantum eigensolver (VQE)~\cite{Peruzzo2014} have been proposed.
Within VQE, one prepares a parametrized quantum circuit as a variational ansatz on the quantum computer, while the ansatz parameters are optimized classically.
Common VQE ansätze include hardware-efficient ansätze (HEA)~\cite{Kandala2017}, unitary coupled cluster (UCC) and its variants~\cite{Romero2019}, ADAPT-VQE~\cite{ADAPT-VQE}, and others~\cite{Ryabinkin2018QCC, Ryabinkin2020}.
Recently, counterdiabatic driving has attracted increasing attention as a shortcut-to-adiabaticity technique for current noisy quantum hardware. In particular, encouraging performance in quantum hardware experiments has been demonstrated for combinatorial optimization problems in Refs.~\cite{PhysRevResearch.4.L042030, Romero2025BFDCQO}. In this work, we build on this concept to develop a VQE algorithm called hybrid digitized counterdiabatic quantum computing (h-DCQC). 
A similar approach for molecular simulations was recently presented in Ref.~\cite{Tancara2026CDADAPT}. However, it is a variation of ADAPT-VQE. The ansatz presented in this work, on the other hand, is static.
\\

To date, quantum hardware experiments that focus on chemistry either investigate small molecules, use a variety of approximations of the wave function methodology, or restrict the electronic structure problem to small active spaces, reflecting current hardware limitations. 
Specifically, VQE studies have been performed on NISQ devices using up to 12 qubits for molecules such as \ce{H2}, HeH$^+$, LiH, BeH$_2$, \ce{H2O}, \ce{N2}, and small reactive intermediates, typically using either minimal basis sets or strongly reduced active spaces, focusing on ground-state energies, potential energy surfaces, or excitation energies~\cite{Peruzzo2014,OMalley2016,Kandala2017,Hempel2018,Colless2018,Arute2020}.
More recent work has further extended the accessible problem size through embedding, quantum subspace methods, and different quantum-centric hybrid workflows~\cite{OBrien2024, Motta2023Sulfonium}. However, these typically rely on aggressive error mitigation and oftentimes hardware-friendly or deliberately small, classically-checkable test cases.
\\

An important application of electronic structure problems in battery research is the calculation of accurate reduction potentials, which determine the thermodynamics of electron-transfer reactions. Reduction potentials are essential for the computational design of new battery materials, as they directly influence cell voltage, energy density, and electrochemical stability. However, obtaining quantitative predictions remains challenging because it requires an accurate description of the electronic structure of both the neutral and reduced species, together with an appropriate treatment of environmental effects~\cite{Xiaomei2021, Marenich2014}. The electronic structure requirements vary considerably across chemically relevant systems, ranging from weakly correlated electrolyte molecules to more strongly correlated redox-active compounds. \\

Although classical methods, such as density functional theory (DFT), have achieved widespread use over the past decades through the development of efficient approximations to the exact solution, they continue to struggle in regimes of strong electron correlation with a pronounced multi-reference character. 
Since inorganic transition metal complexes and clusters often exhibit strong electronic correlations and challenging spin-state energetics, 
they are considered ideal candidates for quantum computing treatments~\cite{Fault_tolerant_application, Reiher2017, ind_relevant}.
Organic materials, on the other hand, are less frequently identified as strongly correlated use cases.
Aromatic systems, for instance, can exhibit significant electronic correlation through their $\pi$-electron delocalization and conjugated $\pi$ systems~\cite{AVAS}, rendering them highly promising candidates to show the advantages of quantum simulations over classical algorithms. 
\\

\begin{figure}[H]
    \centering 
    \includegraphics[width=0.5\textwidth]{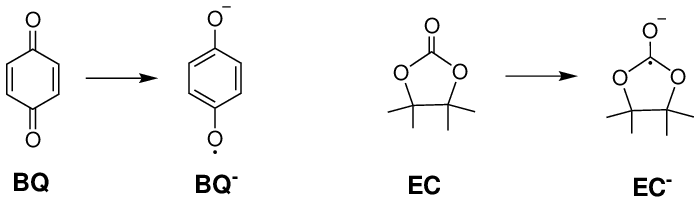}
    \caption{Investigated systems, including their labels. }
    \label{fig:system}
\end{figure}

In this work, we focus on two molecular systems representing distinct classes of organic, battery-relevant materials shown in Fig.~\ref{fig:system}. \textit{p}-Benzoquinone (BQ) is a prototypical redox-active organic molecule and a representative building block of quinone-based organic electrode materials~\cite{DanishOrganic, LayeredOrganic, PerspectiveOrganic}. Owing to its well-characterized electrochemistry and multireference character, it has emerged as a useful benchmark for theoretical studies of electron affinities and reduction potentials~\cite{EA_exp_comp,EA_comp_1,EA_comp_2}. We demonstrate that BQ features strong static correlation between its electrons, which changes during the redox process. This calls for methods that treat correlation energy explicitly to calculate underlying properties accurately.
In contrast, we use ethylene carbonate (EC) as a less strongly correlated reference system.
EC is the most widely used cyclic carbonate solvent in lithium-ion battery electrolytes. Its electrochemical reduction triggers the formation of the solid-electrolyte interphase (SEI), whose properties largely determine battery lifetime, safety, and cycling performance~\cite{Leung_2010,EC_theory_1,EC_theory_2}. 
\\

We present the development and critical assessment of an end-to-end quantum–classical workflow to compute electron affinities, vital components of reduction potentials. Within this framework we combine chemically motivated active-space selection, an analysis of the orbital basis and charge-state dependence, our resource-efficient counterdiabatic VQE approach, realistic hardware-noise modelling, and a posteriori corrections to recover dynamic correlation effects. 
This allows us to assess both the parts of the workflow that can already be treated using compact quantum circuits, and the remaining limitations that prevent quantitatively reliable calculations on present hardware. 
The target quantity is therefore not the active space ground-state energy, but the electron affinity obtained as the energy difference between neutral and reduced charge states of EC and BQ whose electronic structure and correlation character change upon reduction. The resulting workflow allows for a systematic assessment of the accuracy, resource requirements, and remaining limitations of quantum-computing approaches for predicting chemically relevant redox properties on noisy near-term quantum hardware. \\

The remainder of this paper is organized as follows: Section~\ref{sec:theory} introduces the theoretical background, including the electronic-structure methods, quantum algorithms, and computational framework employed in this work. Section~\ref{sec:results} presents the results for the investigated electrochemical systems, covering active space selection, noiseless and noisy quantum simulations, benchmarking against classical methods and experiment, and the evaluation of electron affinities. Computational details are provided in Section~\ref{sec:ComputationalDetails}. Finally, Section~\ref{sec:conclusion} summarizes the main findings and discusses the prospects of quantum computing for electrochemical simulations.

\section{Theory}\label{sec:theory}

\begin{figure}[H]
    \centering 
    \includegraphics[width=0.3\textwidth]{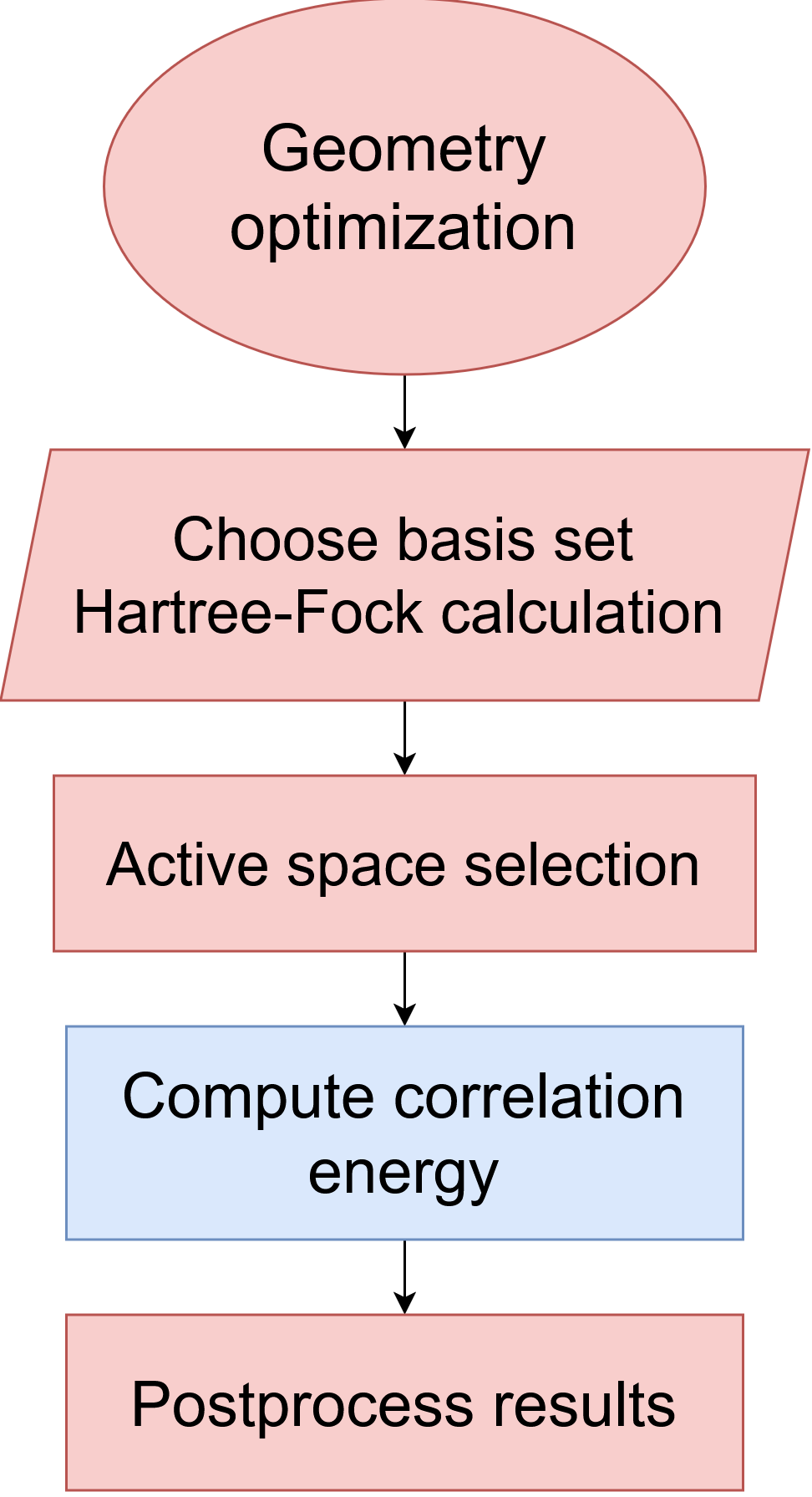}
    \caption{Flowchart that summarizes our workflow. The red parts are done on a classical computer whereas the blue part is done on a simulated quantum computer, and cross-checked classically. Details about the individual steps are provided in Sec.~\ref{sec:ComputationalDetails}.}
    \label{fig:flowchart}
\end{figure}

\subsection{Active Space} \label{sec:active_space}

Because of the limited resources available on NISQ devices, the full multireference problem needs to be confined to a active subspace of molecular orbitals (MO) that captures the dominant static electron correlation effects. 
This means that we perform a FCI calculation within an active space, either on a classical or on a quantum computer, while the rest is typically treated at a mean-field level. We construct a solution wave function as a linear combination of all possible configurations the electrons may take within the selected active space, obeying certain symmetries such as particle number and spin conservation. 
This is called complete active space (CAS) configuration interaction (CASCI). 
We aim to obtain an optimized CASCI wave function using a quantum circuit and compare all our estimated energies to a classical solution. Fig.~\ref{fig:flowchart} shows a flowchart summarizing our workflow, described in the following sections.
\\

The choice of an appropriate active space is a delicate task. In many quantum‑algorithm studies, orbitals situated near the Fermi level are selected. While this strategy suffices to evaluate the quantum algorithm’s performance, it ignores the chemical context of the system and consequently fails to deliver chemically accurate results. A more refined strategy relies either on chemical intuition or on metrics derived from natural‑orbital occupation numbers (NOONs). The former is highly subjective, whereas the latter tends to be ambiguous as it is difficult to define cut-off criteria. Lately, measures based on single-orbital entropies $s_i (1)$ have been proposed~\cite{Active_space_Reiher}, which are defined as
\begin{equation} \label{eq:so_entropy}
   s_i (1) = - \sum_{\alpha = 1}^{4} \omega_{\alpha, i} \ln{\omega_{\alpha, i}}
\end{equation}
with $\omega_{\alpha, i}$, the eigenvalues of the one-orbital reduced density matrix (RDM) for the MO $i$. $\alpha$ represents the four possible spin configurations. $s_i (1)$ quantifies how strongly a particular orbital is entangled with the bath of all other orbitals. Automated selection procedures based on single-orbital entropies of partially converged wavefunctions can be derived from the density matrix renormalization group (DMRG) method~\cite{Active_space_Reiher}. \\

Another quantity crucial for the selection procedure that we have employed is the pair information quantifying the strength of correlation between orbital pairs~\cite{Active_space_HQS}. There are different ways to define a pair information measure. The one we have used is based on an RDM-derived quantity known as the two-electron cumulant~\cite{cumulant_1, cumulant_2}. It is presented in Sec. S1 of the SI. 

\subsection{Multi-configurational measures} \label{sec:multi-measures}
For an impactful application of quantum algorithms to quantum chemistry, it is essential to assess the multi-configurational character of the system under study. For weakly correlated systems a single‑reference description suffices, whereas strongly correlated systems require highly accurate yet computationally demanding classical or quantum multireference methods. \\

A well‑established metric from coupled‑cluster (CC) theory is the $T_1$ diagnostic. It is based on the single-excitation amplitudes $t_1$ from the coupled-cluster singles and doubles (CCSD) ansatz. The expression for $T_1$ is derived by taking a norm of the vectorized form of $t_1$
\begin{equation} \label{eq:T1}
    T_1 = \sqrt{\frac{\textbf{t}_1 \cdot \textbf{t}_1}{N_\text{el}}}
\end{equation}
where $N_\text{el}$ is the number of considered electrons. 
Empirically, values $T_1 > 0.02$ are taken as thresholds that indicate the need for a multireference wave function~\cite{T1_diagnostics}. Even though this measure is widely used and readily available from CCSD amplitudes, it suffers from some well-known limitations. Firstly, it depends on system size and is generally less informative for larger systems~\cite{D1_diagnostics}.
As it is an averaged quantity, it may fail to indicate the presence of a small part of the system that is problematic for single-reference methods~\cite{multiref_transition_metal}.
Furthermore, a large $T_1$ value is not directly related to a multi-configurational character but rather to orbital relaxation induced by dynamic correlation~\cite{ExploringPNOAccuracy}. \\

As a remedy for some shortcomings of $T_1$, notably its size-dependence, the $D_1$ diagnostic was introduced~\cite{D1_diagnostics}. It is defined as
\begin{equation} \label{eq:D1}
    D_1 = \left\| \textbf{T} \right\|_2
\end{equation}
where the right-hand side is the 2-norm of a matrix $\textbf{T}$ consisting of the single-excitation vectors $\textbf{t}_1$. Therefore, it uses the same amplitudes as the $T_1$ value. \\

Another recently developed measure is the entanglement-based $Z_{s(1)}$ diagnostic~\cite{zs1}
\begin{equation} \label{eq:z_s1}
    Z_{s(1)} = \frac{1}{L \ln{4}} \sum_i^L s_i (1)
\end{equation}
where $L$ is the number of orbitals in the active space and $s_i (1)$ are their single-orbital entropies. It allows for the comparison between systems of different sizes. Entanglement is maximized if all possible occupations are equally likely, that is if $\omega_{\alpha, i} = 0.25$ for all $\alpha$ and thus $s_i (1) = \ln{4}$. 
We follow the approach outlined in Ref.~\cite{zs1} and calculate the $Z_{s(1)}$ values based on DMRG calculations.  
We note that $Z_{s(1)}$ is considered less accurate for unequal numbers of electrons and spatial orbitals~\cite{ind_relevant}.
The theoretical maximum value, set by the normalization factor in Eq.~\eqref{eq:z_s1} can only be achieved for an equal number of electrons and spatial orbitals~\cite{zs1}. Changing either artificially skews the diagnostic. Thus, it may be less reliable for anions.

\subsection{Quantum Computation}\label{sec:Quantum_Computation}

Starting from the electronic Hamiltonian \(H_{\mathrm{el}}\) in second quantization, the active-space problem is encoded on a qubit register by means of a fermion-to-qubit transformation, yielding the qubit Hamiltonian \(H_\mathrm{q}\). In this context, Jordan--Wigner, parity, and Bravyi--Kitaev mappings are common choices, differing in how orbital occupations and fermionic parity are distributed across qubits and therefore in the locality of the resulting operators~\cite{Jordan1928,Seeley2012,Tranter2015}. In addition, discrete \(\mathbb{Z}_2\) symmetries of the qubit Hamiltonian can be exploited to taper off redundant qubits~\cite{Bravyi2017,Setia2020}. For molecular electronic-structure problems, this is particularly useful because conserved particle-number and spin-parity sectors can be fixed in advance, thereby reducing the effective Hilbert space without changing the physical spectrum in the target sector.
In the following, we always use a Jordan--Wigner mapping with \(\mathbb{Z}_2\) symmetry tapering. \\

The resulting qubit Hamiltonian is then treated within the VQE framework, in which a parametrized trial state \(|\psi(\alpha)\rangle\) is optimized by minimizing the energy functional
\begin{equation}
E(\alpha)=\langle \psi(\alpha)| H_\mathrm{q}|\psi(\alpha)\rangle .
\end{equation}
The variational state is written as
\begin{equation}
|\psi(\alpha)\rangle
=
U(\boldsymbol{\theta})|\psi_{\mathrm{ref}}\rangle ,
\end{equation}
and is optimized in the usual quantum--classical feedback loop until self-consistency in the energy is reached. $|\psi_{\mathrm{ref}}\rangle$ is a reference state set at the beginning. 
The overall performance of this approach depends crucially on the ansatz $U$: chemically-motivated forms such as unitary coupled cluster can be systematically improved but typically lead to deep circuits, whereas hardware-efficient ans\"atze are shallower yet often less structured, harder to optimize and chiefly do not capture the underlying electronic structure as accurately~\cite{Peruzzo2014,Romero2019,Kandala2017}. \\

In this work, we employ the hybrid digitized-counterdiabatic quantum computing (h-DCQC) ansatz. It is based on translating techniques from shortcuts-to-adiabaticity to a digitized, variational quantum circuit. A similar approach has been applied to molecular simulation~\cite{STA_mol_sim}. In fact, a predecessor of h-DCQC, known as digitized counterdiabatic quantum optimization (DCQO) has already been used for portfolio optimization~\cite{KipuPortfolio}, protein folding~\cite{KipuProteinFolding} and logistics scheduling~\cite{KipuLogistics}. The construction is motivated by counterdiabatic driving and is formulated directly in the encoded qubit space. To this end, one introduces an interpolation between a reference Hamiltonian \( H_{\mathrm{ref}}\) and the target qubit Hamiltonian based on the adiabatic (ad) theorem,
\begin{equation} \label{eq:adiabatic_hamiltonian}
 H_{\mathrm{ad}}(\lambda)=(1-\lambda (t)) H_{\mathrm{ref}}+\lambda (t)  H_\mathrm{q} ,
\end{equation}
where \( H_{\mathrm{ref}}\) can be chosen as the diagonal Hartree--Fock-like part of the Hamiltonian~$H_\mathrm{q}$.
$\lambda (t)$ is known as the scheduling function, which monotonically increases from $0$ to $1$ as the time parameter increases. For brevity, we will drop the explicit $t$-dependence.  
The adiabatic Hamiltonian is then modified by adding additional counterdiabatic (cd) terms, $ H_{\mathrm{ad}} \longrightarrow  H_{\mathrm{ad}} +  H_{\mathrm{cd}}$, where $ H_{\mathrm{cd}} = \dot{\lambda}  A^{(\ell)}_{\lambda}$ is expressed in terms of an adiabatic gauge potential (AGP).
The term allows one to move to a more rapid evolution of $H (t)$ by suppressing non-adiabatic transitions.
The AGP $ A^{(\ell)}_{\lambda}$ is approximated by a nested commutator (NC) expansion~\cite{intro_NC_expansion}
\begin{equation}
\label{eq:agp}
A_{\lambda}^{(\ell)}
=
i\sum_{k=1}^{\ell} c_k^{(\ell)}(\lambda)\,
\underbrace{
\bigl[
H_{\mathrm{ad}},
\bigl[
H_{\mathrm{ad}},
\ldots,
\bigl[
H_{\mathrm{ad}},
}
_{2k-1} 
\partial_{\lambda}H_{\mathrm{ad}}
\bigr]
\ldots
\bigr]
\bigr],
\end{equation}
where $c_k^{(\ell)}(\lambda)$ is the counterdiabatic expansion coefficient and $\ell$ sets the order of approximation.
After the expansion is mapped strings of Pauli operators called Pauli words, the AGP defines a pool of candidate generators~\cite{Berry2009,Sels2017,Hatomura2021,Kolodrubetz2017}. 
This is justified by the observation that in a fast-evolving regime, $\left| \lambda \right| \ll \left| \dot{\lambda} \right|$, the counterdiabatic term dominates the Hamiltonian $H \approx \dot{\lambda}  A^{(\ell)}_{\lambda}$. \\

\begin{figure*}[t]
    \centering
    \includegraphics[width=\linewidth]{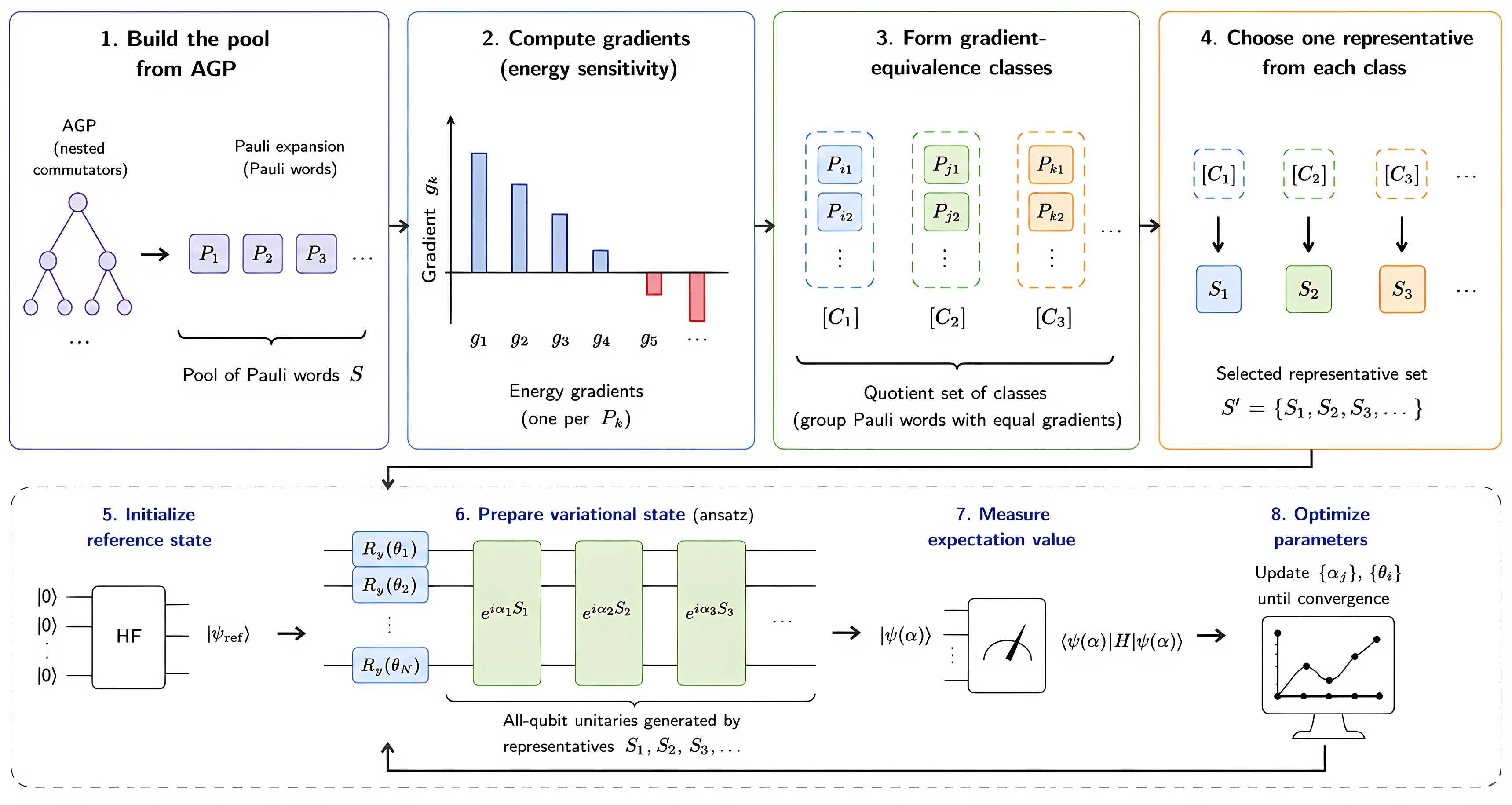}
    \caption{Schematic workflow of the h-DCQC calculation. Starting from the approximate adiabatic gauge potential (AGP), a pool of Pauli word generators is constructed. The generators are grouped into gradient-equivalence classes according to their energy gradients, and one representative is selected from each class to form a reduced operator pool. These representatives define the variational ansatz, which is optimized in a standard VQE loop by preparing the trial state, measuring the energy expectation value, and updating the circuit parameters until convergence.}
    \label{fig:hdcqc_workflow}
\end{figure*}

At first order ($\ell = 1$), the AGP reduces to
\begin{equation} \label{eq:agp_approx}
 A^{(1)}_{\lambda} \propto
[ H_{\mathrm{q}},  H_{\mathrm{ref}}] .
\end{equation}
Because $ H_{\mathrm{ref}}$ contains the same strings of Pauli operators in each basis and only differs in the coefficients, qubit Hamiltonians built in different basis sets are passed through the same \textit{filter}, so the resulting operator pool is largely insensitive to the choice of basis set (see Sec.~\ref{sec:noiseless_sim}). Since this pool is generally too large for direct implementation on NISQ hardware, it is screened using the energy gradient with respect to a generator \(P\),
\begin{equation} \label{eq:energy_gradient}
\left.\partial_\alpha E(P)\right|_{\alpha=0}
=
-i\langle \psi_{\mathrm{ref}}|[ H_\mathrm{q},P]|\psi_{\mathrm{ref}}\rangle ,
\end{equation}
so that only the generators expected to lower the energy most efficiently are retained~\cite{Ryabinkin2020}. 
Due to the large number of terms, the NC operator pool is constructed by grouping the generators into equivalence classes containing elements with the same energy gradient values. For the simple initial state $|\psi_{\mathrm{ref}}\rangle$, two generators have the same energy gradient if they contain $X$ or $Y$ on the same qubits, so we used this method of grouping instead of explicit gradient comparison (this also avoids grouping generators whose equal gradients arise only from Hamiltonian-specific symmetries). Nevertheless, an adjustable threshold for the energy gradient is applied beforehand, discarding generators with gradients below a certain value.
The final h-DCQC circuit is assembled from one or more layers of selected multi-qubit entangling operations from the NC pool, yielding an ansatz that occupies an intermediate position between deep chemistry-inspired constructions and shallow but less structured hardware-efficient circuits. One layer of the NC operators consists of one element from each equivalence class starting with the one corresponding to the largest gradient. The aim of this selection is to avoid biasing the operators based on the initial state. The resulting workflow is summarized in Fig.~\ref{fig:hdcqc_workflow}. \\

The h-DCQC optimization starts from a reference state, for which we always use the Hartree--Fock (HF) determinant $|\psi_{\mathrm{ref}}\rangle = |\psi_{\mathrm{HF}}\rangle$. This corresponds to a single bitstring, i.e. either a $\ket{0}$ or $\ket{1}$ state for each qubit. We have found empirically that adding a layer of parametrized single-qubit \(Y\) rotations on top of the HF state, before the NC operators, helps VQE performance. Hence, it is included in all calculations presented in this work. The idea is to mimic small perturbations to the initial state by slightly rotating the rigid $\ket{0}$ or $\ket{1}$ qubits before the entangling layers.  \\

Since the full qubit Hilbert space contains computational basis states that do not correspond to physically valid electronic configurations, we additionally apply a postselection (PS) procedure that removes contributions from states violating particle-number conservation and renormalizes the filtered state. This suppresses leakage into unphysical sectors and improves the robustness of the extracted active space energies. 
\\ 

ADAPT-VQE provides an alternative to fixed ansatz construction~\cite{ADAPT-VQE}. Starting from a reference state and a predefined operator pool, the algorithm evaluates the energy gradient associated with adding each candidate generator, appends the operator with the largest gradient magnitude to the circuit, and then reoptimizes all variational parameters. This procedure is repeated until the gradients, or equivalently the remaining energy error, fall below a chosen threshold. In its original form, the pool is built from the anti-Hermitian single and double excitation operators used in UCCSD. This is chemically motivated, but it can be inefficient for NISQ applications: the number of excitation operators grows quickly with active space size, each fermionic excitation generally maps to several Pauli terms, and many of the resulting candidate directions are redundant or only weakly relevant for a specific Hamiltonian. This motivates the use of more compact qubit-space pools~\cite{Qubit-ADAPT}.
\\

h-DCQC can be combined with ADAPT-VQE by simply using the NC operator pool in its iterative process, circumventing the fixed selection rules associated with counterdiabatic generators in the original h-DCQC framework. We refer to this as ADAPT-h-DCQC.
This makes the adaptive calculation a useful probe of the approximations made in h-DCQC pool construction. 
While relaxing some of these conditions necessarily results in larger circuits using static h-DCQC, an adaptive loop tests whether they may be arranged more efficiently. \\

A closely related strategy has recently been introduced as counterdiabatic ADAPT-VQE (CD-ADAPT), where an approximate AGP is constructed from nested commutators and its full set of Pauli words is used as the ADAPT-VQE operator pool in~\cite{CD-ADAPT}. 
Therefore, this method employs a different operator pool than ADAPT-h-DCQC, which is more general. 
There are other more subtle differences between the approaches, for example our variant does not explicitly rely on the form of the scheduling function $\lambda$. However, we mainly want to stress that h-DCQC in its original form is a static ansatz.

\subsection{Hardware Considerations and Error Mitigation} \label{sec:noisy_theory}
VQE algorithms are often evaluated by two-qubit gate count and circuit depth as indicators of NISQ feasibility~\cite{Tilly_2022}, with two-qubit gates being particularly impactful due to their higher error rates.
Moreover, transpilation, i.e. transforming the generic circuit to match a particular hardware, has to be taken into account as well. This places limits on the expressibility of the circuit due to its topology, connectivity and basis gates. Therefore, it typically leads to a larger circuit with even more gates. 
Ref.~\cite{VQE_gate_errors} establishes a rough scaling relationship $p \propto N_{II}^{-1}$ between the number of two-qubit gates $N_{II}$ and the maximally allowed gate error probability $p$ to reach a threshold level known in the literature as chemical accuracy.
We note that the definition of chemical accuracy is somewhat arbitrary. For the purposes of this study, we define it as an energy error of $1.6$ mHa. 
\\

To reduce measurement overhead we divide our observables into qubit-wise commuting groups of Pauli words, called Pauli groups from here on. Observables within a group can be measured simultaneously~\cite{Crawford_2021, Gokhale2019}. Hence we only measure a representative observable for each group and reconstruct the rest. 
Another factor to consider is the sampling error due to a finite number of measurements, called shots, $N$. It scales as $1 / \sqrt{N}$, but one also has to take the variance of the observable or group of observables into account. This is elaborated further in Sec. S3.6 of the SI.
\\

As a form of error mitigation, we always perform postselection (PS) which consists of discarding bitstrings that do not preserve the total number of particles.
Note that PS performed on the shot-based emulator is slightly different to the one outlined above for the noiseless simulator. Since we employ a tapered mapper, we can use it only when measuring terms diagonal in the computational basis. For more details, see Sec. S3.6 of the SI.

\subsection{Multireference Perturbation Theory Based on Quantum Measurements} 
While active space methods such as CASCI provide an accurate description of static correlations, they do not capture the dynamic correlations arising from excitations outside the active space. Since the h-DCQC quantum circuit operates exclusively within the chosen active space, the measured energies are limited to the accuracy of a CASCI description in principle. \\

We go beyond this limitation by utilizing multireference perturbation theory which offers an efficient and systematically improvable framework for incorporating dynamic correlation effects on top of the active space reference. Specifically, we employ the spinless formulation of strongly contracted $n$-electron valence state perturbation theory (NEVPT2)~\cite{nevpt2_a_spinless_formulation, nevpt_2_introduction} as a post-processing step to our quantum active space calculations in order to enable chemically accurate descriptions of systems exhibiting both static and dynamic correlations. NEVPT2 is particularly well suited for this purpose due to its size consistency, absence of intruder states, and its reliance on reduced density matrices (RDMs) of the reference wavefunction in the active space, which can be obtained through additional measurements of the quantum circuit. \\

Our workflow proceeds as follows: starting from the h-DCQC-optimized active space wavefunction, we evaluate the required low-order RDMs via quantum measurements. In principle, NEVPT2 requires access to RDMs up to fourth order, whose direct measurement would involve a large number of Pauli expectation values, scaling as $\mathcal{O}\left(L^8\right)$ in the number of orbitals $L$ in the active space~\cite{acs.jctc.5c01353}. To mitigate this measurement overhead, we restrict the quantum measurements to RDMs of lower order and reconstruct the higher order RDMs using standard cumulant reconstruction techniques~\cite{cumulant_reconstruction,meaning_RDMs}, thus reducing the number of measurements drastically. This is a widely used approximation method in electronic structure calculations, for more details see Sec. S4 of the SI.
The measurements are performed by grouping Pauli words corresponding to different RDM elements into qubit-wise commuting sets, allowing their expectation values to be obtained simultaneously. The resulting set of reconstructed RDMs is then used as input to a classical strongly contracted NEVPT2 calculation, which accounts for dynamic correlation effects arising from excitations outside the active space.

\section{Results}\label{sec:results}

\subsection{Organic Electrode Materials as Quantum Computing Use Case} \label{sec:multi_ref_results}

\begin{table*}
\centering
\caption{
Multi-reference diagnostics of molecules in this study and systems from the literature. 
The $T_1$ values are derived from CCSD(T) calculations, whereas the $Z_{s(1)}$ values are derived from DMRG, both performed with the cc-pVTZ basis set. 
$Z_{s(1)}$ values are calculated for the active spaces discussed in Sec.~\ref{sec:as_results}.
They differ slightly for different active spaces sizes but qualitatively lead to the same conclusions. Besides $Z_{s(1)}$ we have also considered other entropy-derived measures calculated within the active space selection process. They generally follow the same trend. For further information see Sec. S2 of the SI.
}

\begin{tabular}{cccccccccc}
\toprule
Molecule & Qubits & Electrons & Orbitals & $Z_{s(1)}$ & $T_1$ & $D_1$ \\ 
\midrule
BQ & 14 & 8 & 8 & 0.212 & 0.043 & 0.237 \\
EC & 14 & 8 & 8 & 0.120 & 0.012 & 0.055 \\
BQ$^{-}$ & 14 & 9 & 8 & 0.154 & 0.015 & 0.080 \\
EC$^{-}$ & 14 & 9 & 8 & 0.106 & 0.015 & 0.070 \\
Fe(III)-NTA LS~\cite{ind_relevant} & 10 & 5 & 5 & 0.207 & 0.076 & 0.166 \\
Fe(III)-NTA IS~\cite{ind_relevant} & 10 & 5 & 5 & 0.299 & 0.013 & 0.029 \\
Methane~\cite{zs1} & & 8 & 8 & 0.04 \\
Benzene~\cite{zs1} & & 6 & 6 & 0.21 \\
Naphthalene~\cite{zs1} & & 10 & 10 & 0.23 \\
Anthraquinone  & & 10 & 9 & 0.35 \\
\bottomrule 
\end{tabular}
\label{tab:multi_measures}
\end{table*}

As motivated above, the main benefits of the investigated quantum algorithms are expected for strongly correlated systems because that is where classical methods do not always give satisfactory answers. To substantiate whether BQ, EC, and their anions (BQ$^{-}$, EC$^{-}$) fall into this category, we compute various established multi-configurational measures (see Section~\ref{sec:multi-measures}) and compare them to a set of benchmark molecules from literature. 
Tab.~\ref{tab:multi_measures} lists all metrics that capture both the entanglement and the multi-configurational character of each system.
Across all of these measures, neutral BQ consistently shows values confirming that it is indeed a strongly correlated system. Its $Z_{s(1)}$ value is above the empirical threshold of 0.2 beyond which multi-configurational methods are advised~\cite{zs1}. 
The measures derived from coupled-cluster calculations, $T_1$ and $D_1$, confirm this, as their values are well above the empirical thresholds for single-configurational treatment of 0.02 and 0.05, respectively. 
This pronounced correlation is likely attributed to the delocalized $\pi$ electrons, which give rise to significant electron correlation effects. However, compared to inorganic complex compounds, highly correlated organic materials are rarely studied in the quantum computing context. Despite the fact that aromatic molecules like benzene and naphthalene, studied in  Ref.~\cite{zs1}, as well as neutral BQ show measures that are comparable to inorganic iron complexes presented in the table. For a more detailed comparison to other common benchmarks see Ref.~\cite{ind_relevant}.
Furthermore, the $Z_{s(1)}$ value for anthraquinone, a larger aromatic organic compound that contains a benzoquinone unit and is used as a cathode material~\cite{CaSn}, points to even stronger correlation effects.
\\

Neutral EC exhibits an intermediate level of electron correlation. Its $Z_{s(1)}$ value is significantly higher than that of methane, a prototypical single-reference molecule, indicating a more pronounced multireference character. However, the value lies only slightly above the empirical threshold of 0.1, beyond which single-configurational methods can generally be applied with confidence. Similarly, the $D_1$ diagnostic is only slightly above, while the $T_1$ value is below its respective empirical threshold. This suggests that while multireference effects are present, they are likely modest and primarily due to marginal electron delocalization within the carbonate functional group.
\\

We observe a pronounced decrease in all correlation measures for BQ$^{-}$ compared to its neutral form. Given the established link between electron delocalization and electron correlation above, this reduction suggests a significant suppression of correlation effects in the anion, potentially due to localization of the added electron on oxygen atoms. This highlights a marked variation in electron correlation across BQ$^{-}$, underscoring the need for explicitly correlated methods to accurately calculate reduction properties from the different states.
For EC$^{-}$ we do not observe the same effect. Even though its $Z_{s(1)}$ value falls slightly compared to the neutral form, and its $T_1$ and $D_1$ values increase a bit, they do not indicate a stark change in its multireference character.
\\

\subsection{Active space selection} \label{sec:as_results}
\begin{figure*}[t]
\centering
    \begin{subfigure}{0.55\textwidth}
        \includegraphics[width=\linewidth]{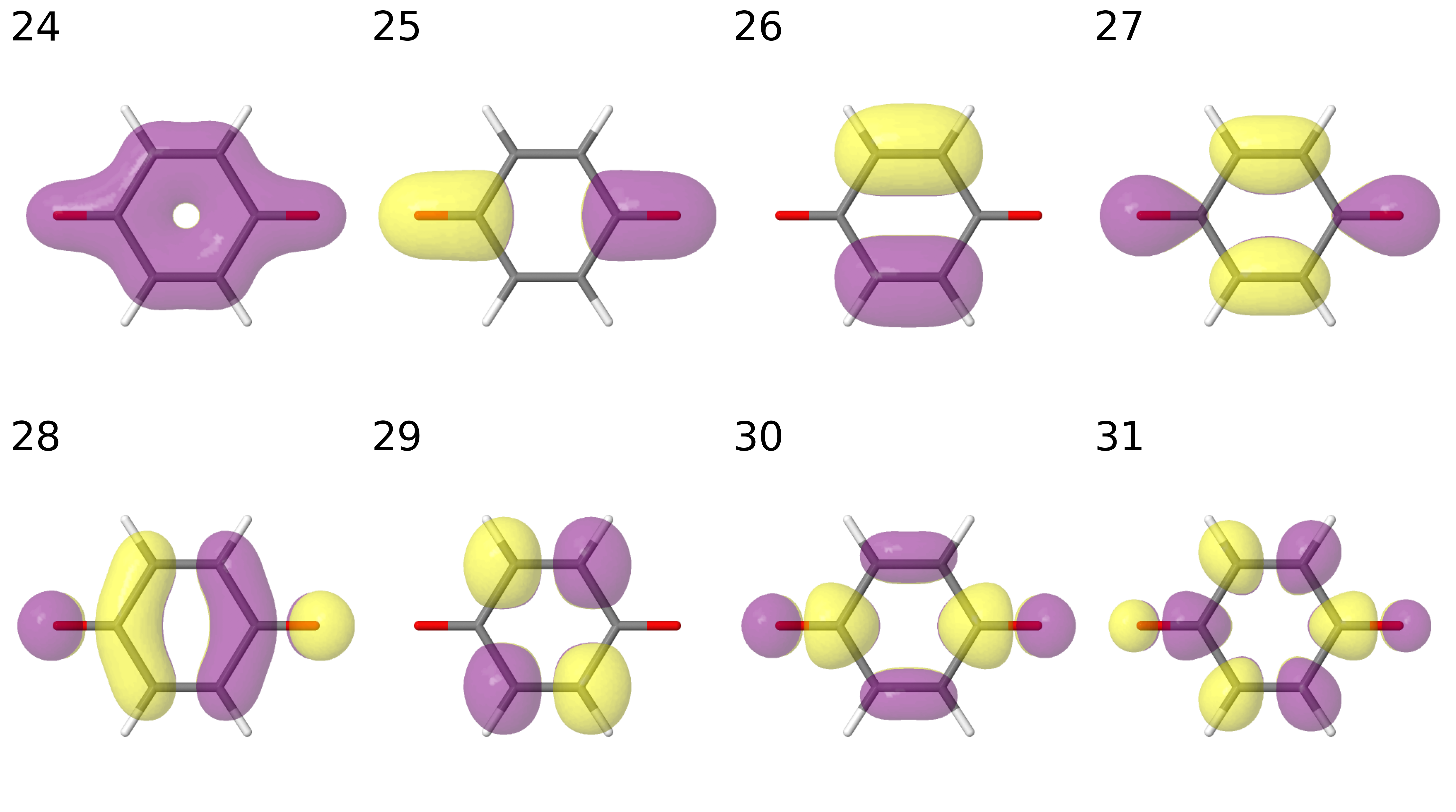} 
        \caption{}
        
    \end{subfigure}
    \hfill
    \begin{subfigure}{0.44\textwidth}
        \includegraphics[width=\linewidth]{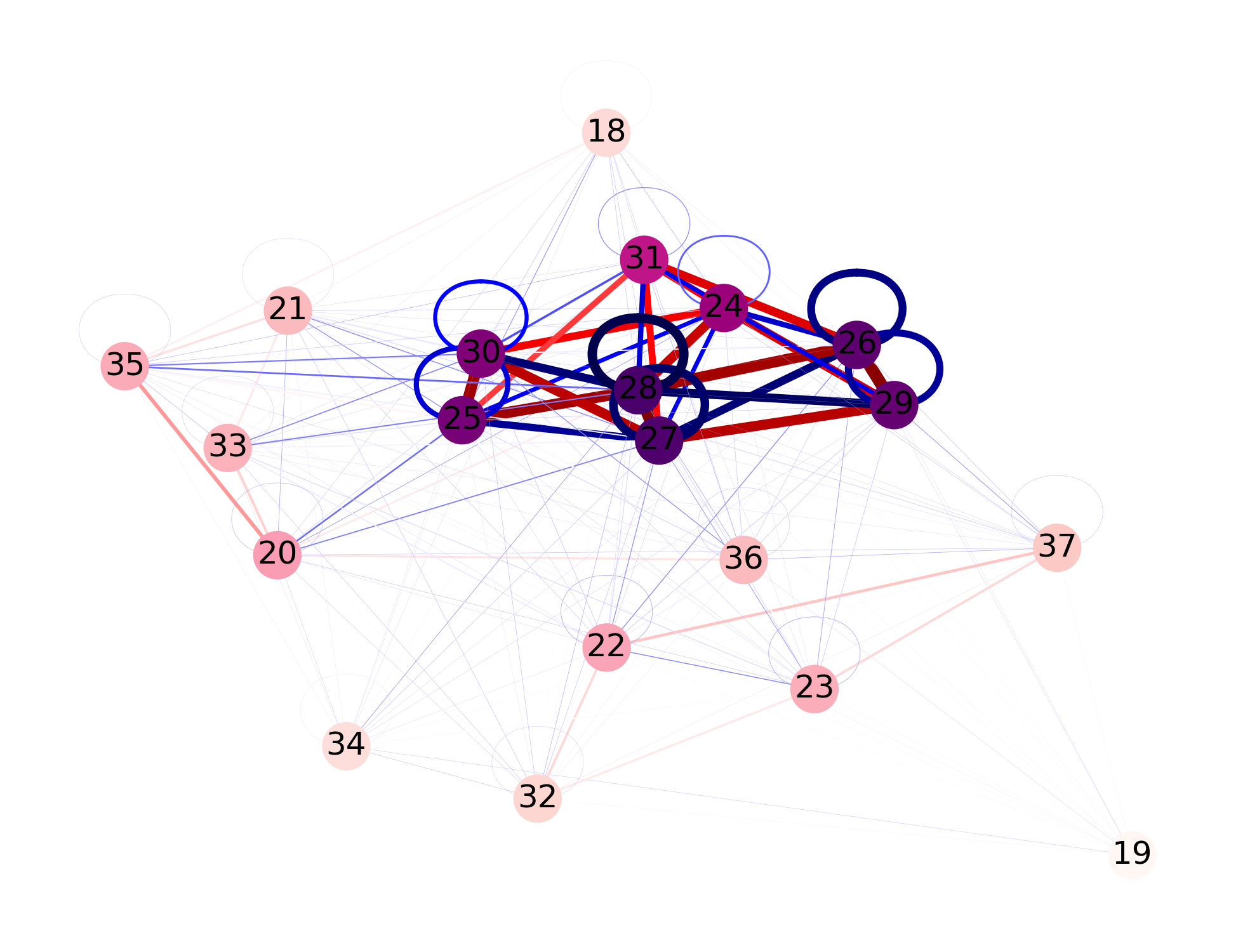}
        \caption{}
    \end{subfigure}
\caption{(a) The active space orbitals showing the eight delocalized $\pi$ orbitals, AS (8, 8), and (b) entanglement map for BQ. Herein, the summed pair information per orbital by the color of the nodes and the pair information between the respective orbitals is represented by the thickness of the lines connecting them. 
AS (6, 6) that we consider for noisy quantum simulations omits orbitals 24 and 31.}
\label{fig:neutral_BQ_AS}
\end{figure*}

Using the orbital‑pair diagnostics for automated active space detection, described in Sec.~\ref{sec:ComputationalDetails}, an active space containing eight $\pi$ orbitals results for the neutral BQ. The corresponding active orbitals, shown in Fig.~\ref{fig:neutral_BQ_AS}, are consistent with Hückel theory, which reduces conjugated systems to their delocalized $\pi$ system. For the anionic species the same eight orbitals are obtained, although their ordering is slightly altered (see Fig. S1).
In the following we abbreviate the active spaces encapsulated by $(N_\text{orbitals}, N_\text{electrons})$ to AS $(N_\text{orbitals}, N_\text{electrons})$.
\\

We emphasize that the choice of active space depends sensitively on the numerical cut‑off criteria and the DMRG settings applied. The impact of different parameters is discussed in Sec. S2 of the SI. 
Further, this selection is sensitive to the choice of orbital basis~\cite{Active_space_Reiher}. For BQ, the selected natural orbitals are centered around the Fermi level, whereas this is not the case for canonical molecular orbitals. Nevertheless, the physical nature of the orbitals remains consistent, both are primarily $\pi$-type orbitals, though their ordering differs between the two representations.\\

\begin{figure}[t]
    \centering 
    \includegraphics[width=0.45\textwidth]{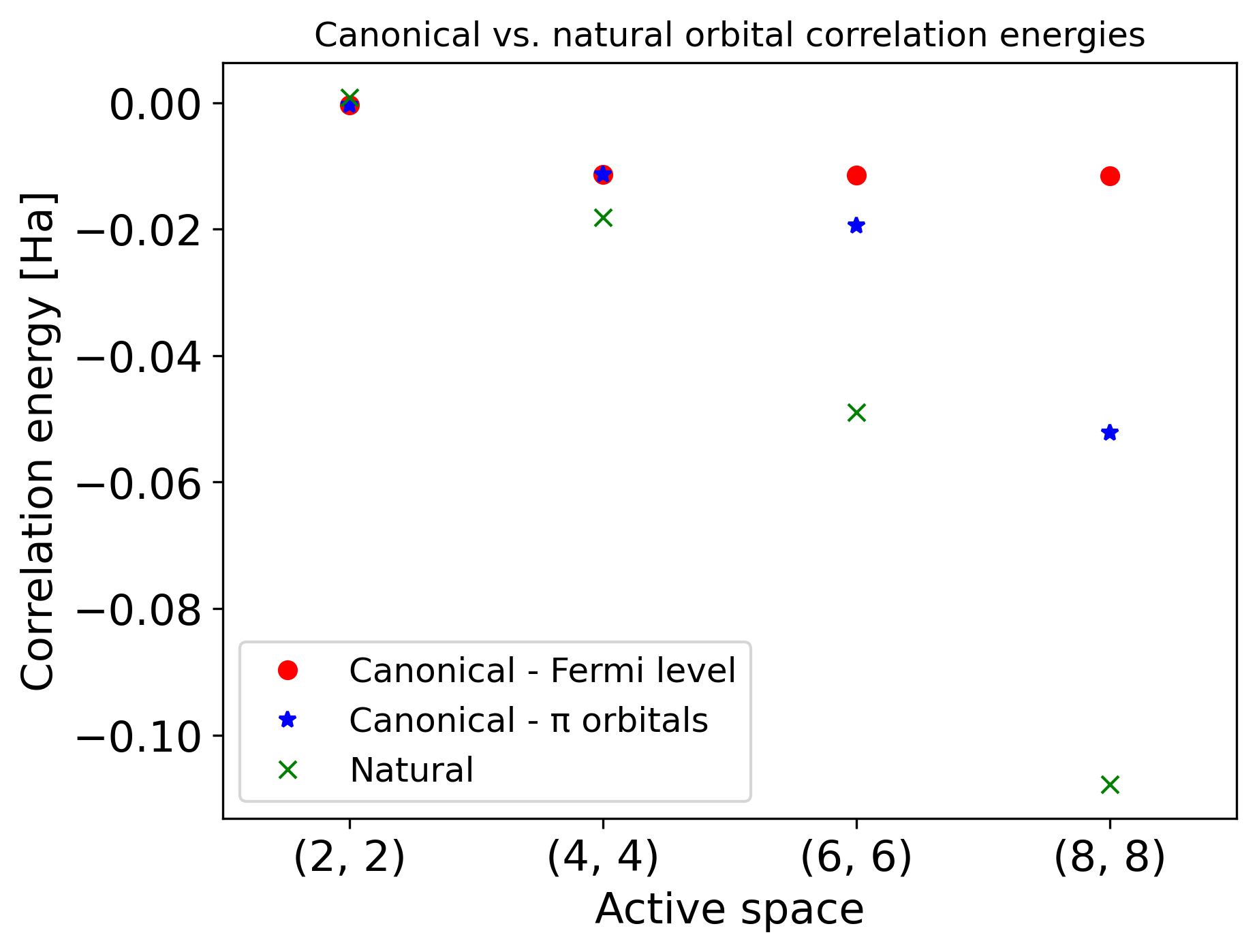}
    \caption{Comparison of the correlation energies, in Hartree (Ha), of different active spaces using canonical and natural orbitals for BQ. For the canonical orbitals we show active spaces consisting of $\pi$ orbitals and orbitals centred around the Fermi level. For natural orbitals these are the same. The correlation energy is defined as the difference between the CASCI energy of the respective active space and the HF energy, $E_\text{corr} = E_\text{CASCI} - E_\text{HF}$.
    }
    \label{fig:nat_canon}
\end{figure}

Importantly, we find that natural orbitals consistently capture a larger fraction of the correlation energy (defined as the difference between the Hartree–Fock energy and the CASCI energy) compared to canonical molecular orbitals of the same active space size. This is illustrated in Fig.~\ref{fig:nat_canon}, which compares the correlation energy as a function of active space size for neutral benzoquinone using both a canonical and a natural orbital basis. We show two sets of canonical orbitals; one centered around the Fermi level and one containing the eight $\pi$ orbitals. For the natural orbitals these two cases would be equal as discussed above.
The results demonstrate that natural orbitals achieve higher correlation energy recovery with significantly smaller active spaces, reflecting their superior ability to describe strong electron correlation. Given their clear advantage in accuracy and efficiency, we adopt natural orbitals as the standard basis for all active space constructions in this work.\\

For the neutral ethylene carbonate, a six-electron, six-orbital active space is identified, incorporating the lone pairs on the oxygen atoms. However, a significant change is observed for the anion. Even though a consistent active space with seven electrons and six orbitals is obtained, the shape of the anion's orbitals differs significantly from the neutral case (see Fig. S2 and S3). This is likely an artefact of the change in geometry upon electron uptake, which results in a less planar configuration. It is noted that this state is metastable with a negative electron affinity in the gas phase~\cite{Leung_2010, EC_theory_1}. Upon reduction of EC, it undergoes ring opening to form an open-chain anion structure. Therefore, in the literature its reaction is usually studied using a solvation model or Li${}^{+}$ for stabilization~\cite{EC_theory_1, EC_theory_2, Performance_DFT_EC}.
However, in this work we focus on the electron uptake process and do not consider subsequent reaction pathways.

\subsection{Noiseless simulations} \label{sec:noiseless_sim}

In this section, we analyze the performance of noiseless quantum simulations for neutral BQ across active spaces of varying sizes and different VQE ansätze by using an idealized state vector approach. 
We focus on the h-DCQC ansatz, introduced in Sec.~\ref{sec:Quantum_Computation}, and compare its performance to two widely used alternatives: the hardware-efficient \texttt{TwoLocal} ansatz (HEA) and the physically motivated unitary coupled-cluster with singles and doubles (UCCSD) ansatz. Moreover, we go beyond the standard static h-DCQC approach where the ansatz is constructed from a fixed, predefined operator pool partitioning and explore how it performs in an ADAPT-h-DCQC setting. 
Here we focus on our main system of interest, neutral BQ. However, analogous scaling behavior is observed in all other molecular systems. For more details see Sec. S3 of the SI.
\\

\begin{figure*}
\centering
    \begin{subfigure}{0.59\textwidth}
        \includegraphics[width=\linewidth]{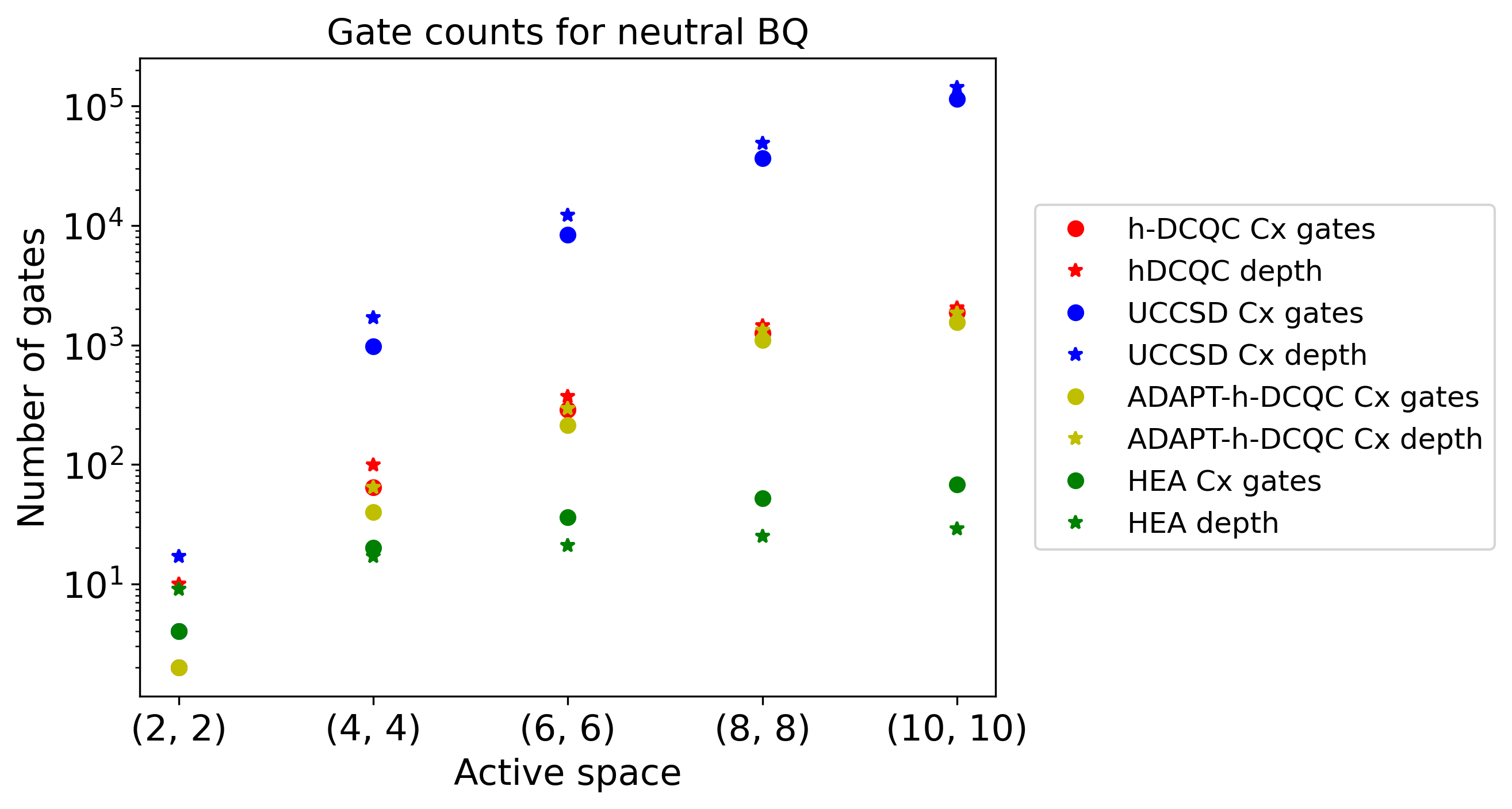} 
        \caption{}
        \label{fig:gate_scaling}
    \end{subfigure}
    \hfill
    \begin{subfigure}{0.39\textwidth}
        \includegraphics[width=\linewidth]{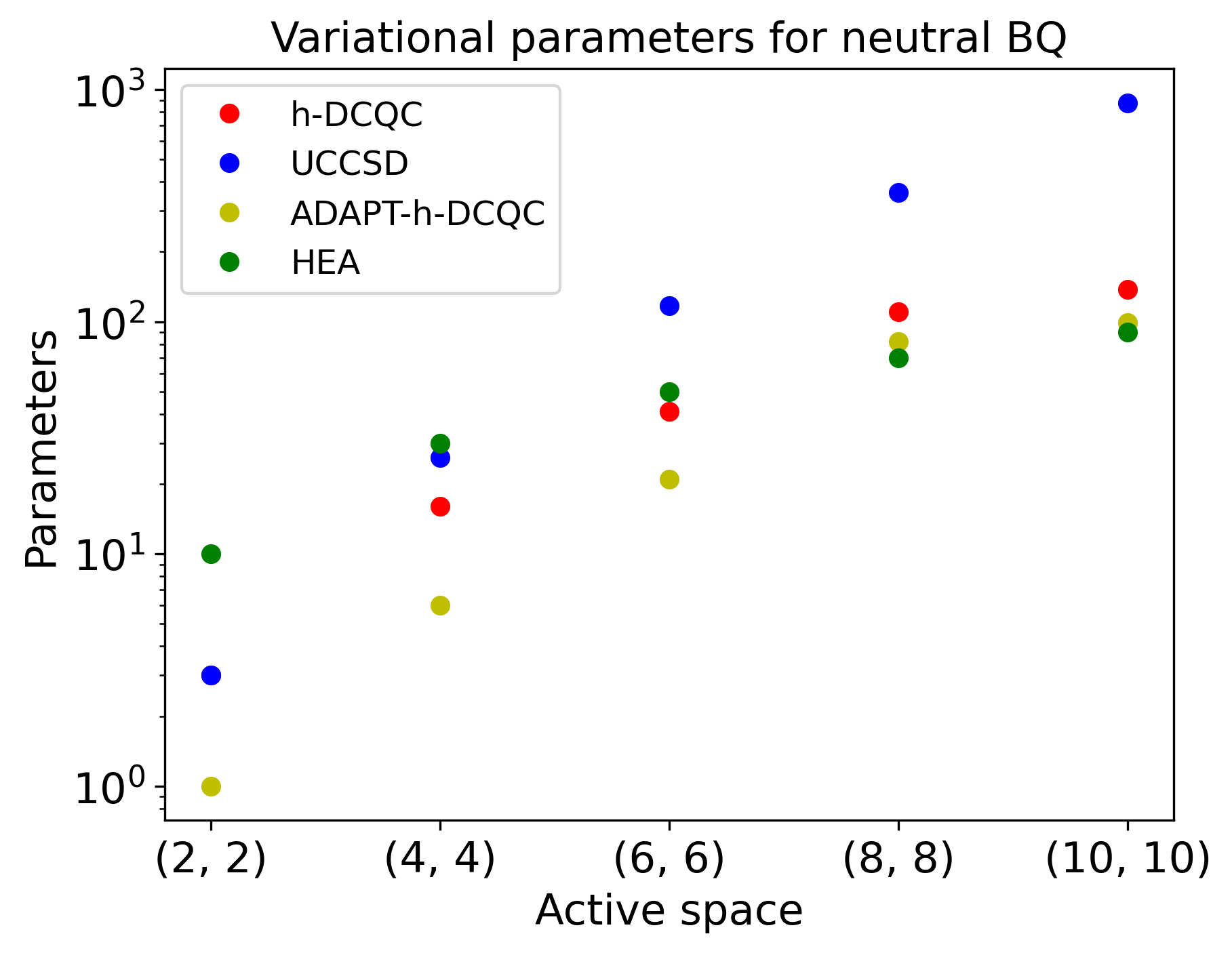}
        \caption{}
        \label{fig:param_scaling}
    \end{subfigure}
\caption{Comparison of (a) the gate requirements and (b) parameters for the quantum circuits constructed based on a h-DCQC, UCCSD, HEA and ADAPT-h-DCQC ansatz.} 
\label{fig:algorithm_scaling}
\end{figure*}

The resource requirements and their scaling behavior for neutral BQ are summarized in Fig.~\ref{fig:algorithm_scaling}. We focus on the circuit depth and the number of two-qubit gates shown in Fig.~\ref{fig:gate_scaling} as relevant factors for the characterization of a quantum circuit. Note that these metrics are derived by decomposing the circuits generated by each ansatz into basic rotation gates directly without any transpilation, providing a hardware-agnostic comparison. We also show how the number of parameters scales for different ansatz types in Fig.~\ref{fig:param_scaling}. \\

\begin{figure}
\centering
\includegraphics[width=1.0\linewidth]{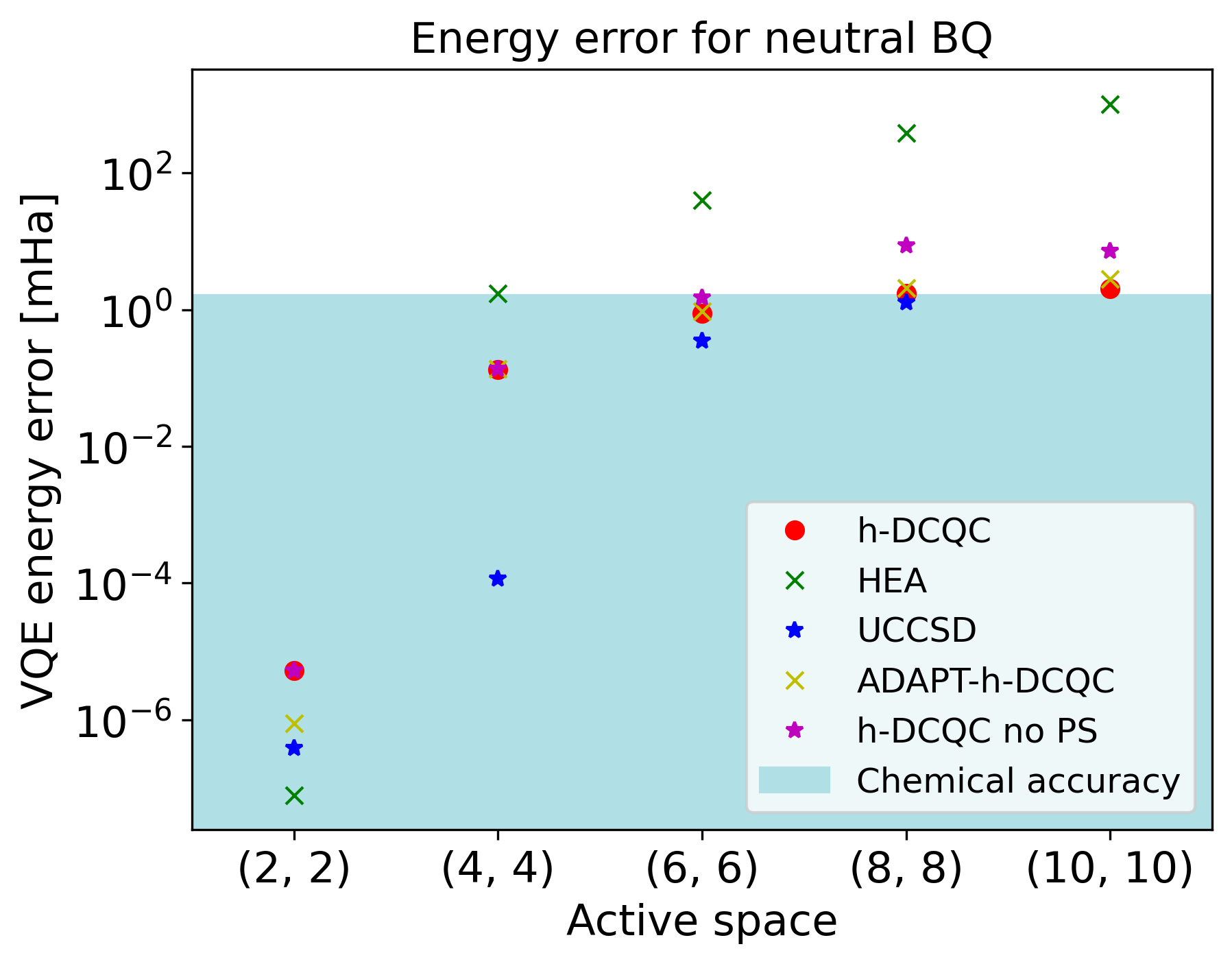} 
\caption{The error of the electronic energy (with respect to the exact CASCI energies) computed using different VQE ansätze for the respective active spaces. The value for AS (10, 10) could not be estimated for UCCSD due to memory restrictions.}
\label{fig:neutral_bq_energy}
\end{figure}

The accuracy of energy estimates for BQ obtained with different ansätze is summarized in Fig.~\ref{fig:neutral_bq_energy}. The reference values are derived from classical CASCI calculations, which provide the exact solution within the chosen active space and basis set. This benchmark thus quantifies how well each quantum ansatz solves the effective electronic structure problem defined by the active space. It is important to emphasize that these results do not represent the exact solution of the full molecular Hamiltonian, as they neglect dynamic correlation effects outside the active space. This issue will be addressed later. The deviation of the VQE to the CASCI energy is compared to a threshold level set by our value for chemical accuracy. \\

In Fig.~\ref{fig:gate_scaling} we see that h-DCQC consistently yields shorter circuits compared to UCCSD while maintaining energy estimates within the range of chemical accuracy up to AS (8, 8) (Fig.~\ref{fig:neutral_bq_energy}). In fact, they are shorter by more than an order of magnitude for the relevant active spaces. However, in both cases we encounter steep scaling in terms of resources and parameters which levels off a bit for larger h-DCQC circuits (Fig.~\ref{fig:param_scaling}). In the SI, Sec. S3.1, we extrapolate the scaling behavior for even larger active spaces, which are beyond the reach of VQE energy estimations, and observe further flattening in terms of resources and a wider gap between h-DCQC and UCCSD. In fact, h-DCQC's gate scaling follows a polynomial trend similar to the known behavior of UCCSD. However, both ansätze quickly reach the limits of NISQ hardware. A more in-depth discussion about the feasibility of quantum circuits can be found in the next section. 
The HEA shows a more stable scaling with system size in terms of gate resources (Fig.~\ref{fig:gate_scaling}) but it introduces a relatively large number of parameters (Fig.~\ref{fig:param_scaling}) and, crucially, leads to considerably worse energy estimates as can be seen in Fig.~\ref{fig:neutral_bq_energy}. \\

Fig.~\ref{fig:gate_scaling} and ~\ref{fig:param_scaling} also show the resources required for the best version of ADAPT-h-DCQC. There are several options for selecting the operator pool from which the circuit is constructed.
In fact, the ADAPT-h-DCQC framework allows us to put the approximative power of several operator pools to the test as discussed in Sec.~\ref{sec:Quantum_Computation}.
Within this setting we find that the standard h-DCQC pool at first order that uses just one element from each equivalence class performs just as well, if not better, than the whole NC pool at first order or other alternatives for most molecules. Since this is exactly the list of operators used to construct the fixed h-DCQC ansatz, it is further validation of the assumptions behind it.
This is the pool used to obtain the data in both figures. 
To get a fair comparison of the resources, we set the cut-off energy for the ADAPT-h-DCQC runs to the energy reached by h-DCQC.
A more in-depth exploration of ADAPT-h-DCQC can be found in Sec. 3.5 in the SI. Besides several operator pools, we explore different energy targets and compare it to other ADAPT-VQE variants. \\

Overall, ADAPT-h-DCQC results in fewer variational parameters which may be beneficial  for optimization, but it produces similar circuit resources. 
When set to a lower target energy, discussed in the SI, the ADAPT runs hint at a simpler circuit structure for the less stongly correlated EC molecules. However, when the energy cut-off is set to the value reached by h-DCQC, there is little to no benefit gained in terms of circuit resources.
Note that ADAPT-h-DCQC struggles to converge to the same energies for larger active spaces, specifically (8, 8) or (8, 9), and even fails to reach chemical accuracy.
This behavior is even mirrored in another flavor of ADAPT-VQE we tested for neutral BQ. Chemical accuracy is only reached for AS (8, 8) by an ADAPT variant with a significantly larger circuit overhead (see Sec. 3.5 of the SI). 
In the case shown in Fig.~\ref{fig:gate_scaling}, it is not even able to converge to the same energy reached by h-DCQC for the (6, 6) active space.
This may hint at some fundamental flaws in ADAPT's so-called greedy selection algorithm, where the operator with the largest gradient with respect to the VQE energy at that iteration is always selected.
It shows how a pre-processed selection of operators from the same pool results in a more accurate energy estimate. Furthermore, because of the considerable classical overhead that comes with adaptive methods we maintain that a fixed h-DCQC ansatz is more advantageous in the herein investigated cases. \\

Finally, consider the accuracy of the energy estimates for all the ansätze mentioned above, summarized in Fig.~\ref{fig:neutral_bq_energy}.
The energy estimates are improved through a PS step that filters out results violating total particle number conservation. We find that this leads to a significant improvement, especially for larger active spaces. PS is applied to all values shown in Fig.~\ref{fig:neutral_bq_energy}, except for the comparison h-DCQC values shown in pink.
We see a decrease in accuracy with increased active space size for all ansätze due to larger circuits. We note that UCCSD behaves similarly and that the gap between the UCCSD and h-DCQC energy accuracies also decreases for larger circuits. Both ansätze become less expressive as the active space increases. For UCCSD the explanation is more apparent; since it is restricted to single- and double excitations, it fails to capture higher-order excitations which are more likely to occur for larger active spaces. 
The interpretation for h-DCQC is less straightforward. It is conceivable that to accurately describe wave functions of larger systems with more electrons and orbitals, the ansatz would need more than one operator per gradient-equivalence class, higher orders in the NC expansion or a different operator weighing to construct the classes. 
This presents a fundamental, ansatz-intrinsic limit in scaling the approach up. 
\\

As mentioned earlier, we observe very similar behavior for the other molecules, though with some caveats.
Even though the same trend in terms of scaling is observed, the circuits generated for the respective active spaces of neutral EC are overall smaller due to its simple structure. Chemical accuracy is also reached even for the larger AS (8, 8); in that case, the difference in two-qubit gates and circuit depth is about 400 gates compared to neutral BQ. 
In stark contrast, the circuits that describe the EC anion require comparatively demanding resources. We observe an increase of almost 1000 gates in both metrics comparing its AS (8, 9) to BQ's AS (8, 8). On the other hand, it does reach energies below chemical accuracy for all the cases considered. Whereas the BQ anion behaves very similarly to the neutral case, with slightly lower circuit resources and reaching energies below chemical accuracy for all active spaces. The exact numbers and figures are presented in Sec. 3 of the SI.
\\

As opposed to UCCSD and the HEA \texttt{TwoLocal}, the circuit topology generated by an h-DCQC ansatz is not independent of the qubit Hamiltonian.
In fact, it creates the operators that mimic electron excitations from the underlying qubit Hamiltonain via Eq.~\eqref{eq:adiabatic_hamiltonian} and~\eqref{eq:agp}. 
The other ansätze are fixed either by the size of the active space and reference state, or the layout parameters applied beforehand, but not by the specific system at hand. 
Therefore, we anticipated that systems with stronger electron correlation would be more challenging to represent accurately, leading to increased quantum circuit complexity. Surprisingly, however, the circuit complexity of the h-DCQC method shows no dependence on the degree of electron correlation in the molecule.
The EC anion exhibits the highest gate and parameter counts relative to active space size, even though it does not display the strongest electron correlation according to the measures discussed in Sec.~\ref{sec:multi_ref_results}. \\
 
Motivated by the widespread use of minimal or small basis sets in existing quantum chemistry implementations on quantum hardware, we examine the basis set dependence. It is a key factor in the accuracy of electronic structure calculations because the basis set inherently defines the upper limit of attainable precision. 
Since the h-DCQC ansatz depends on the qubit Hamiltonian, it also depends on the basis set used for the underlying MO coefficients.
However, we find that the same NC pools are recovered across different basis sets up to negligibly small values in the energy gradients, even for very low gradient thresholds. This follows directly from the basis-set invariance of the first-order adiabatic gauge potential discussed in Sec.~\ref{sec:Quantum_Computation} (Eq.~\eqref{eq:agp_approx}).
Therefore, we are incentivized to use a larger basis set, which generally comes closer to the exact solution. \\

A possible downside of using larger Hamiltonians is the increased measurement cost if we do not perform a state vector calculation. However, we mitigate this by using Pauli grouping (see Sec.~\ref{sec:Quantum_Computation}), such that we observe an approximately equal number of Pauli groups for different basis sets.
To this end, if we only focus on minimizing quantum resources for the most accurate measurement, it is beneficial to use larger, more informative basis sets. \\
 
\subsection{Noisy simulations}
To investigate the behavior of h-DCQC circuits in a realistic NISQ setting, we run a quantum circuit with optimized parameters on a simulated hardware backend. The backend is based on averaged data gathered from IBM's Aachen device (see Sec.~\ref{sec:ComputationalDetails} for details). \\

The practical limitations encountered here are consistent with recent analyses of molecular, gate-efficient ADAPT-VQE calculations on noisy quantum hardware, applied to benzene as a benchmark system~\cite{Limitation_ADAPT_Benzene}. The authors show that compact ansatz construction alone does not remove the severe impact of accumulated gate and measurement errors. 
To save resources, we use noise models in a first step to assess whether the corresponding circuits remain viable at realistic hardware error rates. The h-DCQC circuit for AS (8,8), identified in Sec.~\ref{sec:as_results} as the optimal choice, already exceeds 1000 two-qubit gates before transpilation. Therefore, we focus on the AS (6, 6) for neutral BQ in this section.
We summarize the resources required for the selected circuit in Tab.~\ref{tab:transpiled_resources}. Note that this is a transpiled circuit without measurement gates that represents all observables (Pauli groups). \\

\begin{table}
\centering
\begin{tabular}{ccc}
    \toprule
                            &  Untranspiled  &  Transpiled \\ 
    \midrule
    Two-qubit gates         & 286 & 460   \\
    Depth                   & 371 & 1211  \\
    \bottomrule
\end{tabular} 
\caption{Resources for the optimized h-DCQC circuit describing the (6, 6) active space of BQ, before and after transpilation to IBM Aachen with basis gates \texttt{cz}, \texttt{id}, \texttt{rx}, \texttt{rz}, \texttt{rzz}, \texttt{sx}, \texttt{x}, \texttt{xslow}.}
\label{tab:transpiled_resources}
\end{table}

We analyze the impact of different noise channels by scaling the readout- or gate-error by some factor, both independently and as a whole. Thus we aim to derive quantitative thresholds for achieving chemical accuracy and gauge which errors are more prevalent.
As an error mitigation technique we have employed postselection described in Sec.~\ref{sec:noisy_theory}.  \\

\begin{figure}[t]
\centering
\includegraphics[width=1.0\linewidth]{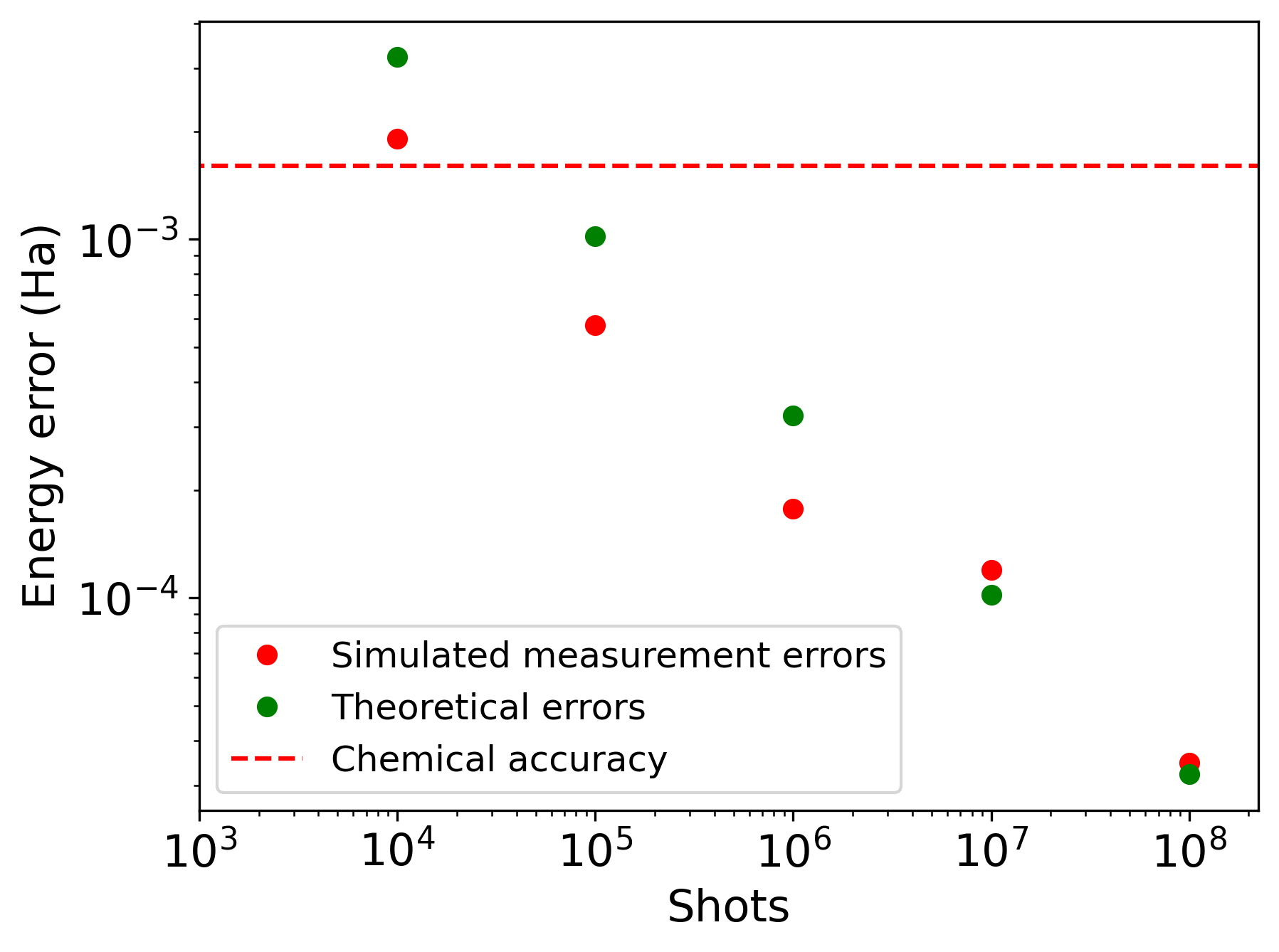} 
\caption{Comparison of a theoretical estimation of shot noise and the estimates from ten runs at each shot count. To isolate the impact of purely shot noise, we have scaled the gate and readout errors to zero for these simulations.}
\label{fig:shot_scaling}
\end{figure}

First of all, we consider the error that stems from a finite number of shots. In Fig.~\ref{fig:shot_scaling}, we compare data gathered from several runs using a noiseless backend and use a rudimentary theoretical scaling model to derive upper bounds for acceptable levels of shot noise. 
Based on the data presented here, we have chosen to use $10^7$ shots per Pauli group. 
This value practically allows us to disregard errors due to shot noise.
The statistical reasoning behind this statement and details regarding the theoretical model are presented in Sec. 3.6 of the SI.
However, it must be stated that this is a very liberal number of shots, which goes beyond realistic computational jobs on actual hardware. \\

\begin{figure}[t]
\centering
\includegraphics[width=1.0\linewidth]{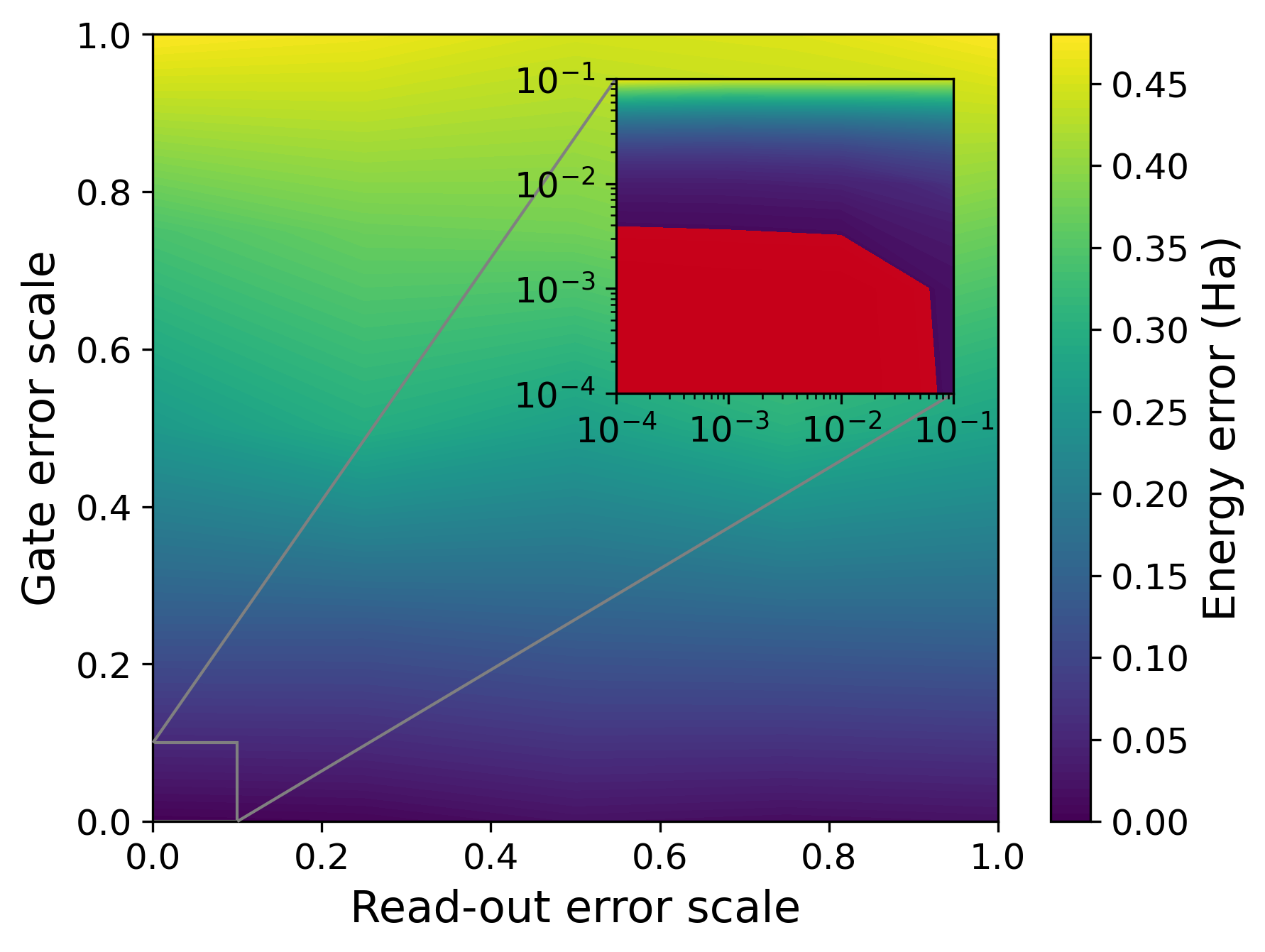} 
\caption{Contour plot showing how the noisy h-DCQC energy error varies with separately scaling the read-out and gate error. The $x$- and $y$-axes show the factors by which the noise channels were scaled. A scale factor of 1 corresponds to the full IBM Aachen noise model. The energy error is defined as the difference between the noisy VQE estimate and the state vector estimate. The red area highlights the region where the energy error falls below our threshold for chemical accuracy.}
\label{fig:noisy_contour}
\end{figure}

After relegating shot noise to a statistically insignificant fraction of the overall energy error, we focus on the gate- and readout noise channels.
Fig.~\ref{fig:noisy_contour} shows how the error of the energy estimate varies by scaling these errors respectively. 
It is immediately apparent that gate errors have a far greater impact on the accuracy of the energy estimate. 
Hence, our investigation highlights the importance of improved hardware, especially gate fidelities, to investigate larger systems of interest.
To reach an energy region below chemical accuracy, marked in red, we had to scale the noise by orders of magnitude. Even though reducing the gate error has an overall higher impact, to reach that level of accuracy the readout error has to be scaled by at least one and the gate error by close to three orders of magnitude.
Note, however, that we do not perform readout error mitigation. Due to postselection, we discard a certain number of shots. We have attempted to reuse these unphyiscal bitstrings using a configuration recovery method described in Ref.~\cite{Robledo2025} but it did not lead to improved results.

\subsection{Benchmark to Experiments and Classical Algorithms} 

Finally, the electronic ground state energies of the neutral ($E_\text{neutral}$) and charged ($E_\text{negative}$) molecules are used to calculate the electron affinity (EA) according to
\begin{equation} \label{eq:el_affinity}
    \text{EA} = E_{\text{neutral}}- E_{\text{negative}} .
\end{equation}
In Table~\ref{tab:benchmark} we compare the EA of BQ with data from the literature, both from computational\cite{EA_comp_1,EA_exp_comp,EA_comp_2} and experimental\cite{EA_exp_comp} studies. 
Note that the experimental results contain zero-point energies, as opposed to our theoretical estimates. However, since the molecular geometries of neutral and anionic BQ are relatively similar, we expect that this is only a minor deviation. \\

\begin{table}[t]
\centering
\caption{
EAs for BQ with different methods in eV. 
The active spaces for the respective anionic molecules contain an extra electron.
The results for the quantum algorithms were computed with a noiseless state vector approach.
}
\begin{tabular}{|c|c|c|c|}
    \hline
                & cc-pVTZ & cc-pVDZ & STO-3G  \\ 
    \hline\hline 
    \multicolumn{4}{|c|}{Mean-field}   \\
    \hline
    Hartree Fock     & 0.69 & 0.55 & -3.57 \\
    \hline
    \multicolumn{4}{|c|}{Density functional theory}   \\
    \hline
    PBE0-D3BJ        & 1.95 & 1.75 & -1.40  \\
    M06-2X           & 1.95 & 1.68 & -1.54  \\
    $\omega $B97x-D4  & 1.84 & 1.62 & -1.62  \\
    \hline
    \multicolumn{4}{|c|}{Single-reference post-Hartree Fock} \\
    \hline
    MP2              &  3.01    &   2.55  &  -2.11 \\
    CCSD(T)          &  1.63    &   1.17  &  -3.52 \\
    \hline
    \multicolumn{4}{|c|}{Multi-reference post-Hartree Fock} \\
    \hline
    CASCI[6,6]             &   0.10  & -0.02  &  -3.66  \\
    CASCI[8,8]             &  -0.48  & -0.59  &  -4.20  \\
    CASCI[12,12]           &  -0.73  & -0.29  &  -3.87  \\
    CASSCF[8,8]            &  -0.48  & -0.59  &  -4.18  \\
    \makecell{CASCI[8,8] \\ + NEVPT2}    &   2.04  & 1.55   &  -3.61  \\
    \makecell{CASSCF[8,8] \\ + NEVPT2}   &   2.02  & 1.55   &  -3.62  \\
    \hline
    \multicolumn{4}{|c|}{Quantum algorithm h-DCQC} \\
    \hline
    h-DCQC[6,6]           &    0.11   &   -0.01   &  -3.64  \\
    h-DCQC[8,8]           &   -0.47   &   -0.54   &  -4.14  \\
    \makecell{h-DCQC[8,8] \\ + NEVPT2}  &    1.92   &    1.44   &  -3.59  \\
    \hline
    \multicolumn{4}{|c|}{Experimental results} \\
    \hline
    Ref.~\cite{EA_exp_comp} & 
    \multicolumn{3}{|c|}{1.85}            \\
    \hline
\end{tabular}
\label{tab:benchmark}
\end{table}

As expected, the Hartree-Fock solutions differ significantly from the experimental results underscoring the need for a correlated treatment.
Despite the system’s strong multi-configurational character, the DFT results for the larger two basis sets are in good agreement with the experimental value, especially for the largest, cc-pVTZ basis. Nevertheless, DFT depends on the choice of exchange-correlation functional, and suffers from a lack of systematic improvability. Hence, we focus on theoretical frameworks in which correlation effects are treated explicitly. \\

Independent of basis set choice the multi-reference methods bound to an active space (CASCI, CASSCF) deviate from the experimentally determined value of $1.85$ eV. Even significant increases of the active space size do not remedy this issue. For example, for the cc-pVTZ basis set, a CASCI calculation with AS (12, 12) results in an EA of $-0.73$ eV or performing a CASSCF calculation with AS (8, 8) yields $-0.48$ eV.
However, including dynamical correlations using perturbation theory resolves the matter.
For the same basis set, we obtain an EA of $2.04$ eV by adding NEVPT2 corrections on top of the CASCI result for AS (8, 8).
Furthermore, this translates well into an idealized h-DCQC workflow, where the quantum circuit models the CASCI wave function. All h-DCQC results are obtained from noiseless state vector calculations and the perturbative corrections are estimated using all RDMs without any reconstruction. We do not have a measurement overhead in this setting. This results in an EA of $1.92$ eV. Note, however, that the slight improvement compared to classical CASCI is coincidental and due to favorable error cancellation between the estimated energies. 
\\

While MP2 and CCSD(T) capture dynamic correlation beyond the active space, they are single-reference methods poorly suited for static correlation and lack systematic improvability. MP2 yields poor agreement with experiment, while CCSD(T) performs well, albeit at prohibitive classical and quantum computational cost. \\

Overall, the EA values computed with DFT are the closest to the experimental result.
However, using CASCI with NEVPT2 corrections yields a comparatively close result for the cc-pVTZ basis set. Moreover, using h-DCQC to construct the optimized CASCI wave function produces promising results in the noiseless case. 
\\

Lastly, the choice of basis set plays a crucial role in achieving accurate results. Results computed using the minimal basis set, STO-3G, do not agree with the experimental data at all, regardless of the method employed. This highlights that minimal basis sets should not be used for quantitative studies.

\subsection{Quantum Measurements of Perturbative Corrections}
As alluded to above, we use the same quantum circuits constructed and optimized for energy estimation to measure RDM elements from which we calculate the NEVPT2 corrections. 
Here, we demonstrate this by computing perturbative corrections with a state vector and a noisy backend estimation, respectively, using the same simulated backend as above without any scaling. \\

We compare quantum-circuit-based calculations to the exact solutions in the classical limit.
Due to memory restrictions, we are not able to perform the noisy estimation with the components for all four RDMs for AS (6, 6). This is where we use the cumulant reconstruction algorithm outlined in Sec. S4 of the SI. We apply the same reconstruction algorithm in the noiseless and classical case for comparison. \\

\begin{table*}
\centering
\caption{EAs in eV, calculated with various NEVPT2 reconstructions using the cc-pVTZ basis set. The noiseless calculations were done with a state vector calculation. The noisy calculations were done with $10^5$ shots per unique Pauli group.}
\begin{tabular}{l|ccc|ccc}
\toprule
\diagbox[width=5em]{}{AS}     &    \multicolumn{3}{c}{(4, 4)}   &   \multicolumn{3}{c}{(6, 6)}    \\
RDMs                          &  Classical & Noiseless  & Noisy  &  Classical & Noiseless & Noisy  \\ 
\midrule
1, 2, 3, 4                            &     1.62   &  1.62    &   0.49   &   1.69   &  1.68  &  - \\
1, 2, 3                               &     1.62   &  1.62    &   0.73   &   1.69   &  1.69  &  -  \\
1, 2                                  &     1.48   &  3.59    &   1.40   &   1.66   &  2.03  &  4.84  \\
\bottomrule 
\end{tabular}
\label{tab:nevpt2_results}
\end{table*}

In the noisy estimation for AS (6, 6), we have to restrict the measured observables to the first- and second-order RDMs, and reconstruct the rest.
Including the 3-RDM requires arrays of about 50 GB to determine the commuting groups of all 71743 Pauli words, whereas including all four orders would already result in TB-sized arrays.
Similarly, we are only able to measure the 1-RDM for AS (8, 8), which would not result in physically meaningful results.  
The circuits corresponding to each Pauli group were sampled with $10^5$ shots, as opposed to the $10^7$ shots used above, for the same reason. \\

Table~\ref{tab:nevpt2_results} summarizes the corresponding energies for various degrees of accuracy. Due to software restrictions we applied postselection only in the noisy calculations, not the noiseless ones. 
The differences between the entries in the classical columns are purely due to imperfections in the reconstruction algorithms. 
This already shows some deviations if one is not using a complete set of RDMs, mainly when the 3-RDM is reconstructed. The gaps are only amplified if quantum circuits are used. 
The values obtained in a noiseless state vector setting using all RDM or just reconstructing 4-RDM shows that the idea of using the h-DCQC-optimized circuit to obtain perturbative corrections is sound in principle. This is also validated by the value listed for AS (8, 8) in Tab.~\ref{tab:benchmark}.
However, if one's goal is to evaluate the practicality of such a calculation on NISQ hardware, then several obstacles in classical pre- and postprocessing, on top of the error stemming from noise, make the results completely unreliable.

\section{Computational Details} \label{sec:ComputationalDetails}
Geometries were optimized with density functional theory (DFT) within the \texttt{ORCA} software package (version 6.0)~\cite{RN204, RN29, RN56}. We use the $\omega$B97x functional~\cite{main_functional} along with the D4 dispersion correction~\cite{disp_corr} and the def2-TZVP basis set~\cite{def2}. Vibrational frequencies were calculated for the optimized structure to confirm the absence of imaginary modes, thereby verifying that the structure corresponds to a true minimum.\\

With the exception of DFT calculations, we use the \texttt{PySCF} software package (version 2.12.1) ~\cite{PySCF2020, PySCF2018, libcint} as a general interface for all quantum chemical calculations.
For highly accurate multi-configurational single-point energies, active spaces of the molecules were determined with a software package described in detail in Ref.~\cite{Active_space_HQS}, relying on single-orbital entropies and cumulant-derived pair information as discussed in Sec.~\ref{sec:active_space}. For all calculations related to the selection and evaluation of active spaces we use the cc-pVTZ basis set~\cite{Dunning}. An initial set of natural orbitals for DMRG is obtained by running a second-order Møller–Plesset (MP2) calculation based on a stable unrestricted HF solution.
We highlight that the resulting active spaces are sensitive to certain settings such as the size of the pre-selected orbital space used for DMRG. We have used a pre-selected space of 20 orbitals for BQ and 30 orbitals, the default setting, for EC. 
Moreover, a single-orbital entropy cut-off needs to be defined, which is set to $0.14$ by default. However, we slightly lowered it to 0.13 to obtain consistent active spaces for the neutral and anionic species. A more comprehensive discussion about the impact of settings and parameters for the active space selection is given in Sec. S2 of the SI. 
To obtain the multi-reference measures presented in Tab.~\ref{tab:multi_measures}, we use an unrestricted version of CCSD where we obtain separate $\textbf{t}_1$ vectors for $\alpha$ and $\beta$ orbitals. Thus we calculate the corresponding diagnostics according to Eq.~\eqref{eq:T1} and~\eqref{eq:D1} separately and then combine them into an average value for each molecule. The same DMRG settings as above are also used to determine the $Z_{s (1)}$ values.
\\

Quantum simulations of the active spaces were performed with IBM's Python library \texttt{Qiskit} 1.3.2~\cite{qiskit2024}. All fermionic active space Hamiltonians were mapped to corresponding qubit Hamiltonians using a Jordan-Wigner mapping with a tapering symmetry reduction of two qubits via $\mathbb{Z}_2$ symmetries~\cite{bravyiTapering}. 
The qubit Hamiltonians are simulated with the VQE methodology, using different ansätze. For the hybrid digitized-counterdiabatic quantum computing (h-DCQC) ansatz (see Sec.~\ref{sec:Quantum_Computation}) we choose the pool of operators from which the circuit elements are drawn from first order ($\ell = 1$) in the nested-commutator (NC) expansion of the adiabatic gauge potential~\eqref{eq:agp}, unless stated otherwise. Due to the large number of operators already at first order, the h-DCQC circuit is constructed by sorting the operators into equivalence classes containing operators with the same energy gradient values and selecting one element from each equivalence class. We use a gradient threshold of $10^{-2}$ Ha for the operators in the NC pool, which did not show a significant difference in the accuracy of the energy estimates compared to a tight default threshold of $10^{-6}$ Ha.  \\

The cut-off energy for the ADAPT-h-DCQC iterations is always set to the energy error reached by h-DCQC for the same active space. 
We also use postselection in this setup because it reduces the number of objective function evaluations significantly. \\

The hardware-efficient ansatz we employ is based on the \texttt{TwoLocal} approach as implemented in Qiskit. The circuit is built on alternating rotation layers, applied to all qubits, and entangling layers. Multiple strategies are possible to set the scheme of two-qubit gate connections that define the latter. We found that a simple linear entanglement works best in our case; i.e. we only entangle qubit $i$ with qubit $i+1$. The ansatz also implements just one type of rotation and two-qubit gate, respectively; $R_Y$ and CNOT. 
We have employed four repetitions of rotation and entangling layers.  \\

We model our simulated hardware backend based on IBM's Aachen computer. It is an example of an up-to-date superconducting quantum computer and features a 156 qubit Heron R2 QPU~\cite{AachenArticle, IBMresources}. 
To avoid any bias arising from an unusual snapshot of the system, we took the average of the calibration data from ten different days for our study.

\section{Conclusion}\label{sec:conclusion}
We demonstrate both the potential and the current limitations of hybrid quantum computing for extracting redox properties of organic battery materials using BQ and EC as representative systems. BQ, with its extensive $\pi$-electron delocalization, exhibits pronounced static correlation, confirmed by multiconfigurational diagnostics which are comparable to inorganic complex compounds like Fe(III)-NTA.
We observe a decrease in correlation upon reduction, which underscores the need for explicitly correlated methods when calculating redox properties. EC exhibits only moderate multireference character and serves as a more weakly correlated benchmark. \\

To achieve chemically meaningful results, we emphasize rigorous quantum chemical pre-processing. Firstly, the use of large basis sets, such as cc-pVTZ, is essential for accuracy and incurs no additional quantum resource cost for the active space, rendering minimal basis sets obsolete. Secondly, active space selection must go beyond the default Fermi-level choice. Orbital entropy and pair information measures are critical for identifying strongly correlated orbitals, especially for canonical orbitals. 
\\ 

Our h-DCQC approach, built from a pruned pool of counterdiabatic generators, reduces circuit depth by over an order of magnitude compared to the most widely used static VQE, UCCSD. It also outperforms HEA in terms of accuracy and several ADAPT-VQE variants in terms of overall resource efficiency and, in some cases, accuracy.
In principle our method yields untranspiled circuits for, say, AS (6, 6) with feasible gate requirements and sufficient accuracy, in the noiseless case, for NISQ hardware.
However, our realistic hardware analysis points to several hurdles that must be overcome for the ground-state calculation to yield sensible results on an actual superconducting device, the most glaring one being the gate errors. 
One might also conceive that an efficient, yet accurate VQE ansatz like h-DCQC could be useful as initial state preparation for quantum phase estimation with the advent of fault-tolerant hardware. This is an active area of research and we refer to Ref.~\cite{QPE_and_VQE, VQE_QPE_Heisenberg, ClassVQAforQPE} for more information.
\\

Taking a step back, we further validate our approach by comparing computed electron affinities to classical benchmarks and experimental data. This demonstrates that accurate predictions require going beyond the active space alone. Only by integrating strongly contracted NEVPT2 with quantum-measured RDMs, capturing dynamic correlation beyond the active space, do we obtain chemically accurate results. AS (8, 8) with NEVPT2 yields an electron affinity of 1.92 eV, in close agreement with the experimental value of 1.85 eV.
However, its implementation would require significant improvements of the existing hardware, and likely some elaborate pre-processing step due to the sheer number of observables one would have to evaluate for one circuit alone. 

\newpage
\section{Acknowledgments}
This project was made possible by the DLR Quantum Computing Initiative and the Federal Ministry of Research, Technology and Space; qci.dlr.de/projects/basiq. The authors gratefully acknowledge the scientific support and HPC resources provided by the German Aerospace Center (DLR). The HPC system CARA is partially funded by ”Saxon State Ministry for Economic Affairs, Labour and Transport” and ”Federal Ministry for Economic Affairs and Climate Action”. 
Further, the authors acknowledge support by the state of Baden-Württemberg through bwHPC and the German Research Foundation (DFG) through grant no INST 40/575-1 FUGG (JUSTUS 2 cluster).
This work contributes to the research performed at CELEST (Center for Electrochemical Energy Storage Ulm-Karlsruhe).

We would like to thank Maria Fernanda Juarez, Konstantin Lamp, Marvin Gajewski and Alejandro D. Somoza for sharing their expertise and engaging in helpful discussions.

\section{Author Contributions}
Filip Novak, Juliane Heitkämper, Birger Horstmann conceptualized and developed the entire workflow including the active space selection, investigation of classical methods used before and after the quantum algorithm, and, finally, the evaluation, testing and appropriate use of h-DCQC. Lorenz Omran contributed in the early stages of development. 

Andreas Tsevas developed the software necessary to perform NEVPT2 calculations using the quantum algorithms. Andreas Tsevas and Elias Walter provided valuable insight into the theoretical foundations and data validation. 

Alejandro Cadavid and Narendra N. Hegade developed and tested the h-DCQC algorithm. Pavle Nikacevic, Archismita Dalal, Mahul Pandey and Gernot Füchsel developed, maintained and extended the underlying software. All of the above provided insights regarding the inner workings of the algorithm throughout the duration of the project. 

\textbf{Filip Novak:} Conceptualization, Methodology, Software, Validation, Formal analysis, Investigation, Data Curation, Writing - Original Draft, Visualization.
\textbf{Juliane Heitkämper:} Conceptualization, Methodology, Validation, Writing - Review \& Editing, Supervision.
\textbf{Birger Horstmann:} Conceptualization, Resources, Writing - Review \& Editing, Supervision, Project Administration, Funding Acquisition. 
\textbf{Lorenz Omran:} Conceptualization, Methodology, Investigation.
\textbf{Andreas Tsevas:} Methodology, Writing - Original Draft, Software.
\textbf{Elias Walter:} Methodology, Writing - Review \& Editing, Supervision.
\textbf{Alejandro Cadavid:} Methodology. 
\textbf{Narendra N. Hegade:} Methodology.
\textbf{Pavle Nikacevic:} Methodology, Software, Visualization, Writing - Original Draft.
\textbf{Archismita Dalal:} Methodology, Software.
\textbf{Mahul Pandey:} Methodology, Software.
\textbf{Gernot Füchsel:} Methodology, Project Administration, Writing - Original Draft.

\clearpage
\onecolumn
\printbibliography

\end{document}